\documentclass[aps,prl,reprint,superscriptaddress,longbibliography,floatfix]{revtex4-2}

\usepackage{amsmath,amssymb}
\usepackage{bm}
\usepackage{graphicx}
\usepackage{dcolumn}
\usepackage{placeins}
\usepackage{CJKutf8}
\usepackage{xcolor}
\usepackage[normalem]{ulem}

\begin{document}

\title{Fractional  Exclusion Statistics in Quantum Holonomy}

\author{Zi-Yang Liu}
\affiliation{Innovation Academy for Precision Measurement Science and Technology, Chinese Academy of Sciences, Wuhan 430071, China}
\affiliation{University of Chinese Academy of Sciences, Beijing 100049, China.}

\author{Xi-Wen Guan}
\email[]{xiwen.guan@anu.edu.au}
\affiliation{Innovation Academy for Precision Measurement Science and Technology, Chinese Academy of Sciences, Wuhan 430071, China}
\affiliation{Hefei National Laboratory, Hefei 230088, People’s Republic of China}
\affiliation{Department of Fundamental and Theoretical Physics, Research School of Physics, Australian National University, Canberra, ACT 0200, Australia}

\noaffiliation

\begin{abstract}

It has long been conjectured that quantum statistics can fractionalize in arbitrary dimensions.
Nevertheless, theoretical characterization and experimental observation of Haldane's fractional exclusion statistics (FES) remain challenging.
In this Letter, using Bethe ansatz, we show that topological energy pumping via  holonomy in one-dimensional interacting two-component Fermi and Bose gases offers a controllable route to realize FES states.
Across the zero-interaction point, charge quantum numbers undergo a distinct abrupt change governed by the winding number $\mathcal W$, while particle quasimomenta are preserved.
Accordingly, full transmutation between dynamical and statistical interactions yields emergent segments with an inner FES plateau at filling $\nu=N_p/N_h=1/\mathcal W$, where $N_p$ particles bind to $N_h$ holes to yield the FES parameter $\alpha=(2\mathcal W+1)/2$  in quasimomentum space for both models.
By contrast, the Fermi gas has two outer plateaus at $\alpha=1$, whereas the Bose gas hosts integer FES plateaus with $\nu=1/(2\mathcal W)$ and $\alpha=2\mathcal W$.
These segmented incompressible  states generate beat oscillations in the zero-temperature one-body correlator, contrasting sharply with Luttinger liquid correlations at infinite coupling.
Such beat oscillations enable precise probing of the magnetic field inside topologically excited states.

\end{abstract}

\maketitle

Interactions can endow collective excitations with statistical properties distinct from those of their constituent particles. 
The fractional quantum Hall effect offers a paradigmatic example, where fractionally charged quasiparticles emerge within a correlated electron system in two dimensions ~\cite{Laughlin1983}.
Going  further, Haldane's  fractional exclusion statistics (FES)  characterizes such statistical properties by describing how adding particles changes the number of available single-particle states via the relation $\Delta d_i=-\sum_j\alpha_{ij}\Delta N_j$~\cite{Haldane1991,Wu1994}. 
Here, $d_i$ counts the single-particle states available to an additional particle of species $i$, and $\Delta d_i$ denotes the change in this count. 
The quantity $\Delta N_j$ is the change in the number of particles of species $j$. 
The exclusion parameter $\alpha_{ij}$ quantifies how this population change alters the single-particle state manifold accessible to species $i$.
Via $\alpha_{ij}$, one may encode the statistical properties of a quantum system in terms of its energy spectrum, irrespective of whether the underlying constituent particles interact.
Interparticle scattering reshapes the particle-hole counting relation and thereby provides a means to quantify statistical exclusion in one-dimensional (1D) and higher-dimensional many-body systems~\cite{BernardWu1994,Khare:1997,Batchelor:2006}.
Notably, non-mutual FES elegantly describes  the statistical properties emerging in collective excitations with interaction-induced particle-hole symmetry breaking in 1D and 2D interacting bosons at quantum criticality ~\cite{Zhang2022}. 

On the other hand, recent topological energy-pumping experiments in a single-component 1D  Bose gas offer a concrete platform to investigate how these effective exclusion rules emerge from atomic scattering~\cite{Zeng2026,Bastianello2026}.
The cycle begins in the weakly repulsive limit of the interaction strength $g_{1\mathrm{D}}$, where the coupling is gradually ramped toward strong repulsion.
It is then quenched from $+\infty$  to $-\infty$, driving the gas across the Tonks-Girardeau (TG) regime onto the super-Tonks-Girardeau (sTG) branch~\cite{Astrakharchik2005,Batchelor:2005,Haller2009,Kao2021,Cui2023}.
Finally, the coupling is brought back to the noninteracting point $g_{1\mathrm{D}}=0$.
Although the Hamiltonian returns to its initial form, the many-body eigenstate evolves onto an excited branch~\cite{Yonezawa2013,Marciniak2025}.
This protocol, referred to as holonomy cycles, is repeated $\mathcal W$  times~\cite{Yonezawa2013,Kao2021}.
Nevertheless, the theoretical characterization and experimental observation of such FES  remain formidable challenges.



\begin{figure*}[t]
	\centering
	\includegraphics[width=0.8\textwidth]{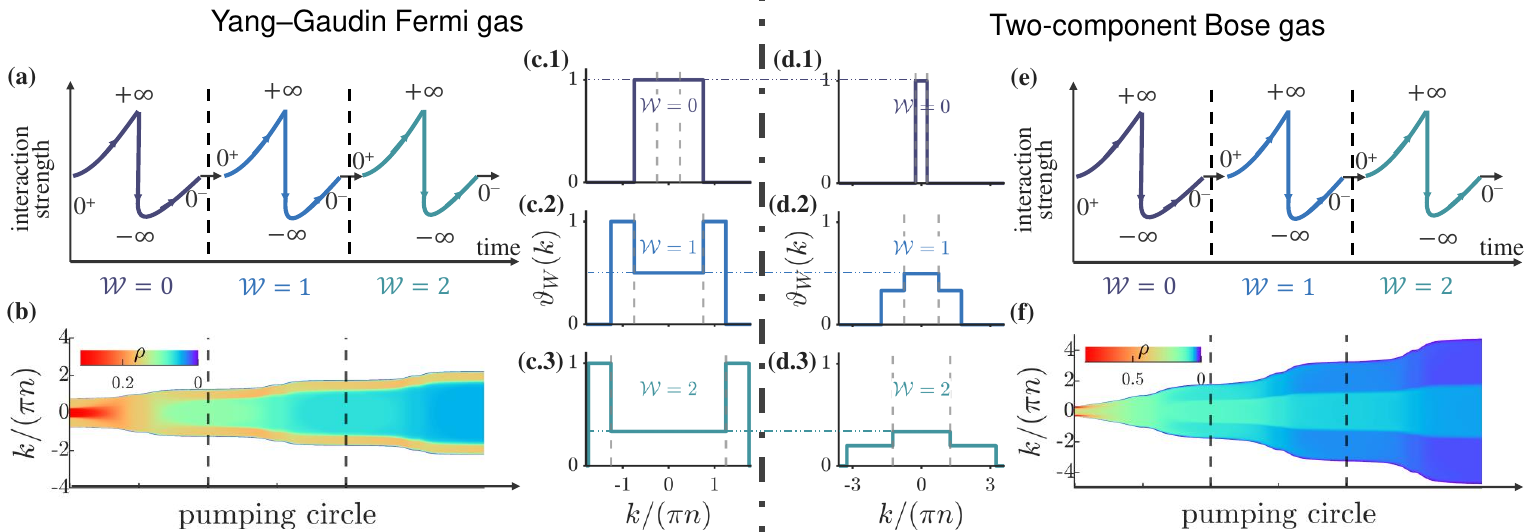}
	\caption{\textbf{Interaction pumping and fractional occupations in the two-component Fermi and Bose gases.}
		\textbf{(a,e)} Schematics of consecutive interaction cycles for the YG model and BG, respectively. Starting from the weakly repulsion  $\gamma=0^{+}$, the interaction is slowly ramped toward  $+\infty$, then across the resonance to $-\infty$, and  returned to $0^{-}$. The arrows indicate the direction of the protocol, while the black  dashed vertical lines separate successive cycles labelled by $\mathcal{W}=0,1,2$.
		\textbf{(b,f)} Evolution of the corresponding charge-root densities $\rho(k)$ along the pumping path at polarization $P=0.5$, see Eq. (\ref{eq:ghd}).  The dashed lines separate successive cycles, and the colour scales represent the density $\rho(k)$.
		\textbf{(c.1)--(c.3)} Occupation numbers at inner plateau $\vartheta_{\mathcal{W}}(k)=1/(\mathcal W+1)$ and outer plateau $\vartheta_{\mathcal{W}}(k)=1$  with  $\mathcal{W}=0,1,2$  for  the YG model at $P=0.5$.
		\textbf{(d.1)--(d.3)}Occupation numbers at inner  $\vartheta_{\mathcal{W}}(k)=1/(\mathcal W+1)$ and outer plateau $\vartheta_{\mathcal{W}}(k)=1/(2\mathcal W+1)$   with  $\mathcal{W}=0,1,2$  for  the BG at $P=0.5$.
 See  the main text on discussion about  the inner boundaries $\pm B_{\mathcal{W}}$ and  the outer edges  $\pm Q_{\mathcal{W}}$.}
	\label{fig:1}
\end{figure*}

\begin{figure}[t]
	\centering
	\includegraphics[width=0.45\textwidth]{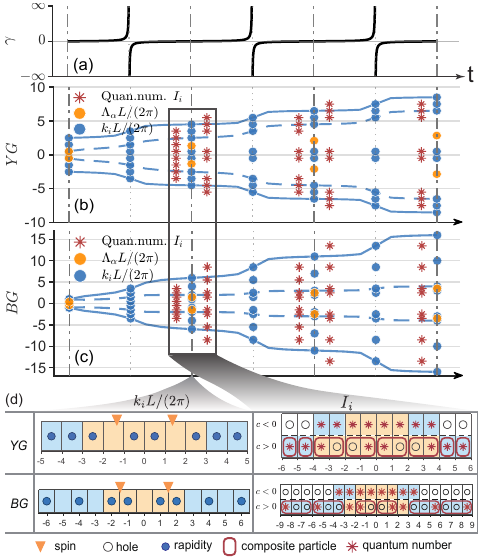}
	\caption{\textbf{Quantum number counting via interaction ramping. }
\textbf{(a)} Three cycles of the ramp protocol $\gamma(t)=\tan t$, parameterized by $t$. Dotted and dash-dotted lines mark $\gamma=\pm\infty$  and $\gamma=0$, respectively.
\textbf{(b,c)} Evolution of scaled charge quasimomenta $k_jL/(2\pi)$, spin rapidities $\Lambda_\alpha L/(2\pi)$, and charge quantum numbers $I_j$ for the YG model (b) and BG model (c). Here $N=L=8$, $M=2$, $P=0.5$. Rapidities evolve continuously through $\gamma=0$, whereas quantum numbers jump discontinuously.
\textbf{(d)} Left column: quasimomenta (blue circles) after one cycle (\(\mathcal W=1\)) for YG and BG at the zero-interaction crossing; spin rapidities (yellow triangles) indicate the inner plateau. Right column: BA quantum numbers, occupied (particles) and unoccupied (holes) vacancies near this zero  crossing. Yellow and blue blocks represent composite particles with bound holes on inner and outer plateaus, corresponding to distinct filling factors $\vartheta$.}
	\label{fig:phase-space}
\end{figure}

\begin{figure*}[t]
	\centering
	\includegraphics[width=0.8\textwidth]{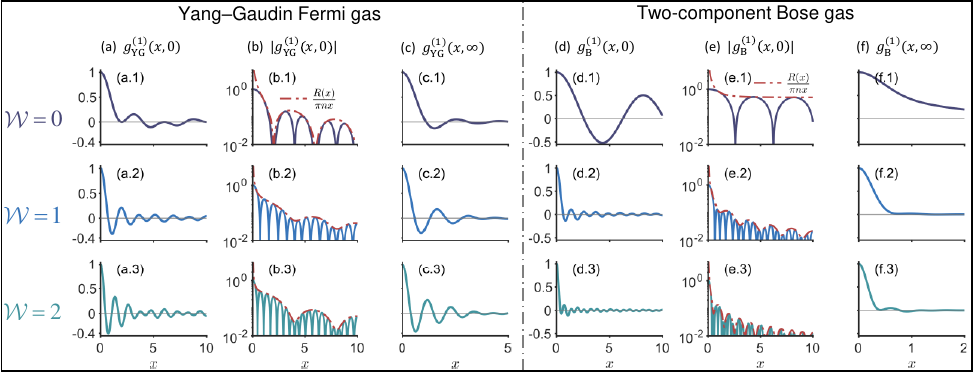}
	\caption{\textbf{One-body correlations generated by interaction pumping.}
		The results are shown for $n=1$ and polarization $P=0.5$, with rows corresponding to $\mathcal W=0,1,2$. Panels (a)--(c) show the YG Fermi gas, and panels (d)--(f) show the two-component BG. At $c=0$, panels (a) and (d) show the signed correlation function $g_{\mathcal W}^{(1)}(x,0)$, while panels (b) and (e) show its magnitude on a logarithmic scale. The red dash-dotted curves show the analytical envelopes $R_X(x)/(\pi nx)$. Panels (c) and (f) show the corresponding correlation functions  in the limit $c\to\infty$.}
	\label{fig:correlations}
\end{figure*}

In this Letter, using exact Bethe ansatz solutions, we uncover  hidden coprime and integral  FES structures in the Yang-Gaudin (YG) Fermi gas and two-component Bose gas (BG) along holonomy cycles,  see Figs.~\ref{fig:1}(a,e)~\cite{Yang1967,Gaudin1967,Li2003}.
Each cycle, as interaction crosses zero from attraction to repulsion, spin and charge quantum numbers undergo an abrupt subtle rearrangement while the momentum distribution remains unchanged. 
Spin-flipped particles (opposite to the majority spin) generate one inner and two outer incompressible states with distinct FES.
Spin polarization controls the quantum state filling factor  and the staircase widths in Figs.~\ref{fig:1}(c,d).
After $\mathcal W$ cycles, assigning a $2\pi\alpha$ pseudoparticle ``flux" gives the composite particle consisting of $N_{\mathrm p}$ and $N_{\mathrm h}$  with filling factor $\nu=N_{\mathrm p}/N_{\mathrm h}=1/\mathcal W$ and  in quasimomentum space, leading to  inner exclusion parameter $\alpha=(2 {\mathcal W}+1)/2$ for both models,  see Fig.~\ref{fig:phase-space}.
Outer-region behaviour differs: the YG gas has no holes ($\alpha=1$), while the Bose gas gives $\alpha=2\mathcal W $  and the filling parameter $\nu=1/(2\mathcal W)$, consistent with the Lieb-Liniger model.
%
%
This signature arises from the nonanalyticity of energy at zero interaction and demonstrates how internal degrees of freedom reorganize incompressible pseudoparticle states bound to fixed hole numbers, breaking particle-hole symmetry.
We further use generalized hydrodynamics (GHD), which captures quasiparticle dynamics under driving, to compute the interaction-strength dependence of quasiparticle distributions~\cite{Bertini2016,CastroAlvaredo2016,Bastianello2019,Scopa2022},  see  distributions  in Figs.~\ref{fig:1}(b,f) and  Supplemental Material (SM) \cite{SM}. 
In the zero-coupling limit, quasiparticle momenta match physical particle momenta, and their distribution becomes piecewise, controlled by $\alpha$.
This segmented FES splitting produces beat oscillations in the one-body correlator, departing from the infinite-coupling Luttinger-liquid prediction; see Fig.~\ref{fig:correlations}.
The beating-wavelength offers a sensitive probe of magnetic field in topologically excited states prepared via quantum holonomy.



{\bf The model and Bethe ansatz equations.}
We consider $N=N_{\uparrow}+N_{\downarrow}$ particles of mass $m$ on a 1D ring of length $L$ with two internal states, governed by the Hamiltonian
\begin{equation}
	\hat{H}=-\frac{\hbar^{2}}{2m}\sum_{i=1}^{N}\frac{\partial^{2}}{\partial x_{i}^{2}}+g_{1\mathrm{D}}\sum_{i<j}\delta(x_{i}-x_{j})-H\hat{S}^{z}.
	\label{eq:Hamiltonian}
\end{equation}
The units set  $\hbar=2m=1$, the contact interaction is characterized by the coupling $c=mg_{1\mathrm{D}}/\hbar^{2}$ and the dimensionless parameter $\gamma=c/n$, with the 1D linear density $n=N/L$. 
The Zeeman field $H$ couples to the system's magnetization $\hat{S}^z=(N_{\uparrow}-N_{\downarrow})/2$, which specifies the spin-flipped particle number $M=N_{\downarrow}$. 
Building  on the exchange symmetry of the wave function, the  Hamiltonian (\ref{eq:Hamiltonian})  describes either the YG model and the two-component BG \cite{GuanRMP2013,Yang1967,Gaudin1967,Li2003}. 
The Bethe ansatz  eigenstates of the two models are characterized  by the charge rapidities $\{k_j\}_{j=1}^{N}$ and spin rapidities $\{\Lambda_\alpha\}_{\alpha=1}^{M}$.
The charge rapidities in the Bethe ansatz equations (BAEs)  for the YG and BG models satisfy, respectively,
\begin{eqnarray}
k_{j}L&=&2\pi I_{j}-\sum_{\alpha=1}^{M}\theta_{1}(k_{j}-\Lambda_{\alpha}),\label{eq:YG-charge}\\
k_{j}L&=&2\pi I_{j}-\sum_{l=1}^{N}\theta_{2}(k_{j}-k_{l})+\sum_{\alpha=1}^{M}\theta_{1}(k_{j}-\Lambda_{\alpha}).
\label{eq:Bose-charge}
\end{eqnarray}
In  both models,   the spin rapidities  satisfy
\begin{eqnarray}
\sum_{j=1}^{N}\theta_{1}(\Lambda_{\alpha}-k_{j})=2\pi J_{\alpha}+\sum_{\beta=1}^{M}\theta_{2}(\Lambda_{\alpha}-\Lambda_{\beta}),\label{BA-Spin}
\end{eqnarray}
where $\theta_{\ell }(x)=2\arctan(2x/\ell c)$ captures the two-body phase shifts, while $I_{j}$ and $J_{\alpha}$ with $j=1,\ldots, N$,   $\alpha =1,\ldots, M$  are integer or half-integer quantum numbers. 
For computational convenience, we take both $N$ and $M$ to be even. In the two-component BG, periodic boundary conditions (PBC) give half-odd-integer $I_j$ and $J_\alpha$, with initial quantum-number sets symmetric about zero. 
The YG gas has a doubly degenerate ground state under PBC when $M$ is even. Following Ref.~\cite{GuanChen2010}, we impose an antiperiodic charge boundary condition to remove this degeneracy. This choice does not affect our state-counting and thermodynamic-limit results. 
%

{\bf Quantum holonomy and FES segments.}
On the repulsive branch of the holonomy cycle, charge rapidities obey the BAEs in Eqs.~\eqref{eq:YG-charge} and \eqref{eq:Bose-charge}.
A quench from strong repulsion to strong attraction drives the system from the TG regime to a metastable sTG state \cite{Astrakharchik2005,Batchelor:2005}.
Dynamical suppression of bound-state formation on the attractive side allows real BAE rapidity solutions to describe the gas-like branch across the full cycle~\cite{GuanChen2010,Girardeau2011}.
Over one cycle, the interaction is tuned from weak attraction to weak repulsion.
The scattering phase $\theta_{\ell }(x)$ accordingly flips sign via $\lim_{c\to0^\pm}\arctan(x/c)=\pm(\pi/2)\operatorname{sgn}(x)$.
At this zero-crossing limit, dynamical interaction fully transmutes into statistical interaction.
Charge quantum numbers are thus reorganized solely via the cycle index $I_i^{(\mathcal W)}$, while charge quasi-momenta stay invariant: $k_i^+=k_i^-$.
Notably, at this  crossing, BAEs acquire $I_i^{(\mathcal W)}$ by adding extra nodes (holes) to preserve wavefunction symmetry.
Explicitly, $I_{j,\mathrm{YG}}^{(\mathcal W)}=j-(N+1)/2+\mathcal W S_j$  for the YG model,
$I_{j,\mathrm{BG}}^{(\mathcal W)}=j-(N+1)/2+\mathcal W(A_j-S_j)$   for the BG model.
Here, $A_j=2j-N-1$  accounts for charge-charge scattering, and  $S_j=2r_j-M$  for opposite-spin scattering.
$r_j$  counts spin $\Lambda$ rapidities below $k_j$,  i.e.   $\{\alpha^\prime  :\Lambda_{\alpha^\prime} <k_j\}$, see SM  \cite{SM}.
%
%
Such quantum-number changes occur only at zero crossing and remain fixed throughout the rest of the interaction ramping.

Figure~\ref{fig:phase-space} illustrates the evolution of charge quasimomenta, spin rapidities, and charge quantum numbers with interaction strength for the YG and BG models.
At the zero interaction crossing,  spin rapidities interleave with charge quasimomenta inside $|k|<B_{\mathcal W}$.
The outer wings $B_{\mathcal W}<|k|<Q_{\mathcal W}$ carry no spin rapidities.
$B_{\mathcal W}$ and $Q_{\mathcal W}$  denote the inner boundary and outer edge of the occupied distribution, respectively.
We label the outermost charge roots $I_1=-Q, \, I_N = Q$, and the roots bounding the inner region $\pm I_B$.
The total Bethe slots in these regions are $\Omega_{\mathrm{in}}=2I_B+1$  and $\Omega_{\mathrm{out}}=2I_Q+1-\Omega_{\mathrm{in}}$.
The filling factor $\vartheta=\mathcal N/\Omega$ then reads, for the YG model: $\vartheta_{\mathrm{YG}}^{\mathrm{in}}=1/(\mathcal W+1)$, $\vartheta_{\mathrm{YG}}^{\mathrm{out}}=1$.
For the BG model: $\vartheta_{\mathrm{BG}}^{\mathrm{in}}=M/[M+\mathcal W(M-1)]$, $\vartheta_{\mathrm{BG}}^{\mathrm{out}}=1/(2\mathcal W+1)$.
 In  the thermodynamic limit, these reduce to
\begin{eqnarray} 
\begin{array}{c|cc}
 & \vartheta_{\mathrm{YG}} & \vartheta_{\mathrm{BG}}\\[2pt]\hline
|k|<B_{\mathcal W}
& \dfrac{1}{\mathcal W+1}
& \dfrac{1}{\mathcal W+1}\\[7pt]
B_{\mathcal W}<|k|<Q_{\mathcal W}
& 1 & \dfrac{1}{2\mathcal W+1}.
\end{array}\label{table}
\end{eqnarray} 
These imply that, given the composite-particle filling factor $\nu =N_p/N_h =1/ \mathcal W$ on the inner plateau for the two models; there are no holes for the YG model on the outer plateau, while $\nu  =1/(2 \mathcal W)$ for the BG model.

In the SM \cite{SM}, we present the BAEs for both models in terms of the quasimomentum particle and hole distribution functions $\rho(k)$ and $\rho_h(k)$.
Explicitly, at the zero crossing, there emerges a universal particle-hole symmetry-breaking structure: $\rho^{h}(k) = \frac{1}{2\pi}-\alpha(k)\rho(k)$, where $\alpha$ denotes the non-mutual FES parameter.
As shown in the right column of Fig.~\ref{fig:phase-space}(d), we treat
each charge root and its share of the holes generated by the interaction cycles as one composite particle. With
$\rho^{\mathrm t}(k)=\rho(k)/\vartheta_{\mathcal W}(k)$ and
$s=\operatorname{sgn}(c)$, the parameter $\alpha(k)$ of the composite particles satisfies
\begin{eqnarray}
\alpha_{\mathcal W}^{\mathrm{YG}}(k)\rho(k)
&=&\frac{\rho(k)}{\vartheta_{\mathcal W}(k)}
-s\int_{-B}^{B}\varphi_1(k-\Lambda;c)\sigma(\Lambda)\,\mathrm d\Lambda,
\label{alpha-1}\\
\alpha_{\mathcal W}^{\mathrm{BG}}(k)\rho(k)
&=&\frac{\rho(k)}{\vartheta_{\mathcal W}(k)}
-s\int_{-Q}^{Q}\varphi_2(k-k';c)\rho(k')\,\mathrm dk' \nonumber\\
&& +s\int_{-B}^{B}\varphi_1(k-\Lambda;c)\sigma(\Lambda)\,\mathrm d\Lambda
\label{alpha-2}
\end{eqnarray}
for the YG and BG models, respectively. 
Where $\varphi_\ell(x)=\frac{s}{2\pi}\partial_x\theta_\ell(x)$,  $\theta_\ell(x)$ is given in the Eqs. (\ref{eq:YG-charge}) and (\ref{eq:Bose-charge}); while $\sigma(\Lambda)$ is the spin rapidity distribution function satisfying the BAEs (\ref{BA-Spin}), also given in SM \cite{SM}. 

From Eqs. (\ref{alpha-1}) and (\ref{alpha-2}), we identify distinct FES in the inner and outer quasimomentum regions as $c\to 0^+$: $\alpha^{\mathrm{in}} =1/ \vartheta_{\mathrm{YG}}^{\mathrm{in}}-\frac{\text{sign}(c)}{2}=(2{\mathcal W}+1)/2$, $\alpha^{\mathrm{outer}} = 1$ for the YG model; $\alpha^{\mathrm{in}} =(2{\mathcal W}+1)/2$,  $\alpha^{\mathrm{outer}} = 2\mathcal W $ for the BG model,  see Fig.~\ref{fig:phase-space}(a,b,c). 
At zero crossing, the  inner plateaus support coprime FES  $\alpha=p/q$, where coprime integers $p,q$  depend only on the cycle number $\mathcal W$,  see Fig.~\ref{fig:phase-space}(d) and    SM \cite{SM}.
Left column in Fig.~\ref{fig:phase-space}(d) sketches the FES in quasimomentum space  after one cycle.
For $\alpha>1$, this counting breaks the particle-hole one-to-one correspondence \cite{Zhang2022}.
This signature manifests particle-hole symmetry breaking enforced by the BAEs~\eqref{eq:YG-charge} and~\eqref{eq:Bose-charge}. 
In right column of Fig.~\ref{fig:phase-space}(d), the blue block denotes a composite particle characterized by the inner and outer filling parameters  $\vartheta_{\mathrm{YG,BG}}^{\mathrm{in}}$ and $\vartheta_{\mathrm{YG,BG}}^{\mathrm{out}}$.
Moreover, for the interaction $c\to \pm \infty$ in the holonomy,  the incompressible states exhibit   $\alpha^{\mathrm{in,out}} =1/ \vartheta_{\mathrm{YG, BG}}^{\mathrm{in,out}}$, given in the (\ref{table}). 
%
%
%

It is important to note that the filling parameter $ \vartheta_{\mathrm{YG, BG}}$ remains fixed throughout the interaction ramp, except at the zero-crossing point.
By contrast, the statistical parameter $\alpha$ evolves with the ramp via quasimomentum rearrangement, but remains unchanged in the limits $c\to 0^\pm $.
%
%
Using the BAE relation between $k$  and $I$, we obtain the density distributions satisfy $\rho^{\mathrm{in, out}}=[2\pi\alpha^{\mathrm{in,out}}]^{-1}$  in terms of composite particles, where $\alpha^{\mathrm{in,out}}$ solely depend on $\mathcal  W$,  see SM \cite{SM}.
As $c\to0^\pm$,  $\rho(k)$ matches the atomic momentum distribution, rendering these predicted plateaus experimentally observable~\cite{Jacqmin2012,Zeng2026}.
%
%
%


 {\bf Generalized hydrodynamic evolution.}
 In the thermodynamic limit, discrete charge and spin rapidities are replaced by particle  and hole densities $\rho_a(\lambda)$ and $\rho_a^{\mathrm h}(\lambda)$, with $a$ indexing charge and spin sectors  standing for  $\lambda =k, \, \Lambda$.
The associated filling \(\vartheta_a=\rho_a/(\rho_a+\rho_a^{\mathrm h})\) defines the local thermodynamic macrostate \cite{YangYang1969,GuanRMP2013}.
For the spatially uniform interaction ramp \(c(t)\), generalized hydrodynamics advects these fillings through rapidity space~\cite{Bertini2016,CastroAlvaredo2016,Scopa2022}.
\begin{equation}
	\partial_t\vartheta_a(\lambda,t)
	+a_a^{\mathrm{eff}}(\lambda,t)
	\partial_\lambda\vartheta_a(\lambda,t)=0,
	\quad
	a_a^{\mathrm{eff}}
	=\frac{f_a^{\mathrm{dr}}}{(p_a')^{\mathrm{dr}}},
	\label{eq:ghd}
\end{equation}
where $f_{a}(\lambda)=\partial_{t}c(t) \sum_{b}\int\mathrm{d}\mu\,\partial_{c}\Theta_{ab}(\lambda-\mu;c(t))\rho_{b}(\mu)$ and $\Theta$ is the scattering phase-shift matrix. 
The generalized force generated by $\dot c(t)$, and dressing ``dr"  accounts for scattering with the instantaneous state~\cite{Bastianello2019}. 
The resulting charge-root-density evolution along the pumping protocol is shown in Figs.~\ref{fig:1} (b) and (f). 
Away from $c=0$, the fillings are conserved along the rapidity-space characteristics, while the effective acceleration transports the boundaries $B_{\mathcal W}$ and $Q_{\mathcal W}$. 
At the zero crossing, this smooth evolution is supplemented by the local holonomy matching rules, which relabels the Bethe quantum numbers and generates the vacancies of holes in  next pumping branch.
The comparison with finite-size Bethe roots and the dependence on $N$ and $M$ are given in  SM \cite{SM}.

{\bf Spatial correlations and beat  frequency.}
For a homogeneous gas, the normalized equal-time one-body correlation function is $g^{(1)}(x,c)=n^{-1}\sum_{s=\uparrow,\downarrow}\langle\hat{\Psi}_{s}^{\dagger}(x)\hat{\Psi}_{s}(0)\rangle$.
 As $c\to0^{+}$, the physical momenta coincide with the Bethe rapidities, so $g^{(1)}(x,0)=n^{-1}\int\rho(k)e^{ikx}\,\mathrm{d}k$. For $\mathcal W >  0$, the one-body  correlator takes the form 
\begin{equation}
g_{\mathrm{YG}}^{(1)}(x,0)
=\frac{R_{\mathrm{YG}}(x)}{\pi nx}
\sin\!\left[
\frac{Q_{\mathcal W}^{\mathrm{YG}}+B_{\mathcal W}^{\mathrm{YG}}}{2}x
+\phi_{\mathrm{YG}}(x)
\right].
\label{eq:g1-YG}
\end{equation}
On the weakly repulsive branch after $\mathcal W$ cycles, the inner boundary is $B_{\mathcal W}^{\mathrm{YG}}(0^{+})=\frac{\pi n}{2}(2\mathcal W+1)(1-P)$, and the outer boundary is $Q_{\mathcal W}^{\mathrm{YG}}(0^{+})=B_{\mathcal W}^{\mathrm{YG}}(0^{+})+\pi nP$. 
The envelope factor $R_{\mathrm{YG}}(x)$ is modulated by $\cos[(Q_{\mathcal W}^{\mathrm{YG}}-B_{\mathcal W}^{\mathrm{YG}})x]$. The beat wavenumber is therefore $k_{\mathrm{beat}}^{\mathrm{YG}}=Q_{\mathcal W}^{\mathrm{YG}}-B_{\mathcal W}^{\mathrm{YG}}=\pi nP=2\pi s^{z}$, where $s^{z}=nP/2$ is the magnetization. In the BG model, the corresponding wavenumber is $k_{\mathrm{beat}}^{\mathrm{BG}}=2\pi\mathcal W nP=4\pi\mathcal W s^{z}$. As shown in Fig.~\ref{fig:correlations}(b), the analytical curve $R_{\mathrm{YG}}(x)/(\pi nx)$ traces the slowly varying envelope of $\lvert g_{\mathrm{YG},\mathcal W}^{(1)}(x,0^{+})\rvert$. The spatial period of the envelope modulation defines the beat wavelength $\lambda_{\mathrm{beat}}=2\pi/k_{\mathrm{beat}}$, see SM \cite{SM}.

On the other hand, in the strongly repulsive limit $c\to\infty$, we evaluate the correlation function using Fredholm determinants. For the results shown at $n=1$, $g^{(1)}(x,\infty)=n^{-1} \sum_{\beta}G_{\beta}(x)$ with $\beta =\uparrow, \downarrow$, where
\begin{align}
G_{\beta}(x)
&=\langle\hat{\Psi}_{\beta}^{\dagger}(x)\hat{\Psi}_{\beta}(0)\rangle
\nonumber\\
&=\det[I+a_{\beta}v_c+p_{\beta}R_c]
-\det[I+a_{\beta}v_c].
\end{align}
For determinant numerical evaluation, see SM \cite{SM} and Ref.~\cite{Patu2019}.
Figure~\ref{fig:correlations} plots  $g^{(1)}(x,c)$ at $c=0$ and $c\to \infty $     after $\mathcal W=0,1,2$  interaction cycles.
At infinite repulsion, the charge interval of the unpumped two-component Bose gas is fully filled, and the correlation function shows no oscillations.
 Pumping generates FES staircases, yielding damped oscillations for  $\mathcal W=1,2$.
These Friedel oscillations signal quantum interference of composite particle wavefunctions scattered by local perturbations (surface steps) in the two models.
For $c=0\) and \(\mathcal W\geq 1$, the energy density of the pumped YG state is $E_{\mathrm{YG}}=Q_{\mathcal W}^{3}/(3\pi)+[(1-2\mathcal W)/(3\pi(2\mathcal W+1))]B_{\mathcal W}^{3}$.
Magnetic field is conjugate to spin polarization: $H=(2/n)\,\partial E/\partial P$. Substituting $Q_{\mathcal W}\) and \(B_{\mathcal W}$ into the energy gives
\begin{equation}
H_{\mathrm{YG}}
=\pi^{2}n^{2}(2\mathcal W-1)P
\left[2\mathcal W P-(2\mathcal W+1)\right].
\end{equation}
The beat wavelength therefore determines the spin polarization P, from which the magnetic field $H(P)$ can be extracted.
This provides a route to measure the magnetic field via one-body correlations, also see  SM \cite{SM}.




\textit{\bf Conclusion.---} 
We have showed that interaction cycles produce FES plateaus in two-component integrable Fermi and Bose gases due to the  characteristic abrupt change of charge quantum numbers at zero-interaction crossing.
This redistribution is governed by spin rapidities and constrained by wavefunction exchange symmetry, exposing the underlying quantum holonomy.
Spin polarization generates one inner and two outer incompressible FES states with distinct statistical parameters in quasimomentum space:
the inner exclusion parameter reads $\alpha=(2 {\mathcal W}+1)/2$ for both models, while outer plateaus follow free-fermion statistics $\alpha=1$ for the YG model and  $\alpha=2\mathcal W$ for the BG.
Inner plateaus host coprime FES $\alpha=\frac{p}{q}=\frac{3}{2}, \frac{5}{2},\cdots$  in both models, unlike outer plateaus that admit integer FES.
%
%

These structures bear clear experimental signatures.
FES states are directly accessible through quasimomentum distributions, in particular \(\rho^{\mathrm{in, out}}=[2\pi\alpha^{\mathrm{in,out}}]^{-1}\) at zero interaction.
Two characteristic sharp boundaries in the rapidity distribution create a beating pattern in the one-body correlation function.
The beating wavelength depends on polarization and encodes the local magnetic field.
Finite-size and thermodynamic-limit BAEs and GHD consistently capture this quantum-state redistribution and its evolution.
Rapidity-distribution and correlation-function measurements provide a direct route to verify these effects in the two-component quantum gases.

\begin{acknowledgments}
{\bf Acknowledgments.} X.W.G acknowledges support from the NSFC key grants No. 92365202, U25D8013, and the Innovation Program for Quantum Science and Technology 2021ZD0302000.
He is also partially supported by the Innovation Program for Quantum Science and Technology 2021ZD0302000.
They acknowledge partial support from Quantum Science and Technology-National Science and Technology Major Project under Grant No. 2023ZD0300404 and the National Key R\&D Program of China under Grant No. 2022YFA1404104.		
\end{acknowledgments}


\clearpage\newpage
\setcounter{figure}{0}
\setcounter{table}{0}
\setcounter{equation}{0}
\def\thefigure{S\arabic{figure}}
\def\thetable{S\arabic{table}}
\def\theequation{S\arabic{equation}}
\setcounter{page}{1}
\pagestyle{plain}

\begin{widetext}

\section*{Supplementary Material}
\begin{center}
	{Zi-yang Liu, Xi-Wen Guan}
\end{center}

In this Supplementary Material, we present detailed derivations of the key results reported in the main text.

We provide here the derivations and technical details supporting the results presented in the manuscript.
\begin{itemize}
\renewcommand{\labelitemi}{--}
\item Section~\ref{sec:sm-counting} follows the Bethe quantum numbers through the noninteracting crossing for the Yang--Gaudin and two-component Bose gases. The resulting shifts give the inner and outer fillings after an arbitrary number of interaction cycles.
\item Section~\ref{sec:sm-correlations} derives the one-body correlation functions at weak coupling, identifies their beating wavelength and envelope, and relates the beat signal to the spin polarization and magnetic field.
\item Section~\ref{sec:sm-ghd} takes the thermodynamic limit of the finite-size counting. It derives the filling recursions at the crossings and formulates the generalized-hydrodynamic evolution between them.
\item Section~\ref{sec:sm-fes} calculates the exclusion statistics parameters for both gases after an interaction cycle.
\end{itemize}

\section{Finite-size Bethe-ansatz counting and phase-space splitting}
\label{sec:sm-counting}

This section starts from the finite-size Bethe-ansatz (BA) equations and derives the change in available phase space produced by an adiabatic interaction cycle. Continuity of the gas-like eigenstate across $c=0$ requires a relabeling of the BA quantum numbers that depends on the local ordering of charge and spin rapidities. This produces different counting rules in the central interval $[-B,B]$ and in the outer intervals $[-Q,-B]\cup[B,Q]$, and hence a piecewise filling profile.

\subsection{Yang--Gaudin gas}

\subsubsection{Model, quantum numbers, and the sign-function limit}

Let a two-component Yang--Gaudin (YG) Fermi gas occupy a ring of circumference $L$. Set $N=N_{\uparrow}+N_{\downarrow}$ for the total particle number and $M=N_{\downarrow}$ for the number of spin-down particles. The corresponding densities are $n=N/L$ and $n_{\downarrow}=M/L$. Parameterize the population imbalance by $P=(N_{\uparrow}-N_{\downarrow})/N=1-2M/N$, so that $n_{\downarrow}=\frac{n}{2}(1-P)$. We take $N$ and $M$ to be even, with $0\leq M\leq N/2$. The analysis is restricted to the metastable gas branch, on which no bound pairs form and all BA roots remain real throughout the cycle. The charge and spin rapidities are ordered as $k_1<\cdots<k_N$ and $\Lambda_1<\cdots<\Lambda_M$, respectively.

With the phase convention $\theta_\ell(x;c)=2\arctan(2x/(\ell c))$, the logarithmic nested BA equations read~\cite{Yang1967,Gaudin1967,GuanRMP2013}
\begin{align}
k_{j}L & =2\pi I_{j}-\sum_{\alpha=1}^{M}\theta_{1}(k_{j}-\Lambda_{\alpha};c),\quad j=1,\ldots,N,\label{eq:YG_BAE_charge}\\
\sum_{j=1}^{N}\theta_{1}(\Lambda_{\alpha}-k_{j};c) & =2\pi J_{\alpha}+\sum_{\beta=1}^{M}\theta_{2}(\Lambda_{\alpha}-\Lambda_{\beta};c),\quad\alpha=1,\ldots,M.\label{eq:YG_BAE_spin}
\end{align}

Under periodic boundary conditions, the YG Bethe quantum numbers satisfy
\begin{equation}
I_j^{\mathrm{PBC}}\in\mathbb Z+\frac{M}{2},
\qquad
J_\alpha^{\mathrm{PBC}}\in\mathbb Z+\frac{N-M+1}{2}.
\label{eq:YG_parity}
\end{equation}

For the even $N$ and $M$ considered here, this gives $I_j^{\mathrm{PBC}}\in\mathbb Z$ and $J_\alpha^{\mathrm{PBC}}\in\mathbb Z+\frac12$. The two lowest blocks of $N$ consecutive charge quantum numbers are
\begin{align}
I_-^{\mathrm{PBC}}
&=\left\{-\frac{N}{2},-\frac{N}{2}+1,\ldots,\frac{N}{2}-1\right\},\nonumber\\
I_+^{\mathrm{PBC}}
&=\left\{-\frac{N}{2}+1,-\frac{N}{2}+2,\ldots,\frac{N}{2}\right\},
\label{eq:YG_PBC_blocks}
\end{align}

These blocks are centered at $-1/2$ and $+1/2$, respectively, and form a degenerate pair.

To remove this degeneracy and simplify the finite-size calculation, for even $M$ we follow the convention of Ref.~\cite{GuanChen2010}. We impose an antiperiodic boundary condition in the charge sector and use the shifted charge quantum numbers
\begin{equation}
I_j=I_j^{\mathrm{PBC}}+\frac12\in\mathbb Z+\frac12.
\label{eq:YG_shifted_I}
\end{equation}

For the even $N$ and $M$ used here, the reference quantum numbers can therefore be written as
\begin{equation}
I_j^{(0)}=j-\frac{N+1}{2},
\qquad
J_\alpha^{(0)}=\alpha-\frac{M+1}{2}.
\label{eq:YG_centered_blocks}
\end{equation}

In the following, we denote the charge quantum numbers in this convention by $I_j$. The same half-unit shift is added to every charge quantum number, so it cancels from all quantum-number differences:
\begin{equation}
I^{+}-I^{-}+1
=I_{\mathrm{PBC}}^{+}-I_{\mathrm{PBC}}^{-}+1.
\label{eq:YG_shift_invariance}
\end{equation}

It therefore leaves the finite-size numbers of available Bethe states and the corresponding sector-averaged fillings unchanged. Alternative branch or parity conventions produce only $O(L^{-1})$ shifts of the finite-size momentum boundaries and give the same boundaries in the thermodynamic limit.

Here $\mathcal W=0,1,2,\ldots$ counts the number of completed interaction cycles. The zero-centered state in Eq.~\eqref{eq:YG_centered_blocks} defines the reference branch $\mathcal W=0$.

In the limit $c\to0^\pm$, the scattering phases become sign functions. With $s=\operatorname{sgn}(c)$, the limiting phase is $\lim_{c\to0^\pm}\theta_\ell(x;c)=s\pi\operatorname{sgn}(x)$. The BA equations~\eqref{eq:YG_BAE_charge} and~\eqref{eq:YG_BAE_spin} reduce to
\begin{align}
\frac{k_{j}^{(s)}L}{2\pi} & =I_{j}^{(s)}-\frac{s}{2}\sum_{\alpha=1}^{M}\operatorname{sgn}(k_{j}-\Lambda_{\alpha}),\label{eq:YG_charge_limit}\\
\frac{s}{2}\sum_{j=1}^{N}\operatorname{sgn}(\Lambda_{\alpha}-k_{j}) & =J_{\alpha}^{(s)}+\frac{s}{2}\sum_{\beta=1}^{M}\operatorname{sgn}(\Lambda_{\alpha}-\Lambda_{\beta}).\label{eq:YG_spin_limit}
\end{align}

Multiplying Eq.~\eqref{eq:YG_spin_limit} by $s$ and introducing $\widetilde J_\alpha=sJ_\alpha^{(s)}=J_\alpha$ gives the same spin equation on both sides of the crossing. For the consecutively filled spin sector, $J_\alpha=\alpha-(M+1)/2$.

Define $q_\alpha$ as the number of charge rapidities $k_j$ below the spin rapidity $\Lambda_\alpha$:
\begin{equation}
q_{\alpha}=\#\{j:k_{j}<\Lambda_{\alpha}\}.\label{eq:q_alpha_def}
\end{equation}

There are $N-q_\alpha$ charge roots above $\Lambda_\alpha$, so $\sum_j\operatorname{sgn}(\Lambda_\alpha-k_j)=2q_\alpha-N$. For the spin roots, strict ordering and $\operatorname{sgn}(0)=0$ give $\sum_\beta\operatorname{sgn}(\Lambda_\alpha-\Lambda_\beta)=2\alpha-M-1$. Substituting these sums and the consecutive values of $J_\alpha$ into Eq.~\eqref{eq:YG_spin_limit} gives
\begin{equation}
\frac{1}{2}(2q_{\alpha}-N)=\left(\alpha-\frac{M+1}{2}\right)+\frac{1}{2}(2\alpha-M-1).
\label{eq:yg-spin-rank}
\end{equation}

Solving for $q_\alpha$ yields
\begin{equation}
q_{\alpha}=\frac{N}{2}+2\alpha-M-1 \label{eq:q_alpha}
\end{equation}
that gives a strong restriction on the choice of the inner plateau state. 

At weak coupling,  i.e. $c\to 0$, this counting gives the interlacing pattern $k_{q_\alpha}<\Lambda_\alpha<k_{q_\alpha+1}$. The charge roots adjacent to the two extreme spin rapidities form  the inner region containing all spin rapidities. We denote the left and right boundary indices by $j_-^*$ and $j_+^*$, corresponding to the indexing $\alpha=1$ and $\alpha=M$, respectively:
\begin{equation}
j_{-}^{*}=q_{1}=\frac{N}{2}-M+1,\quad j_{+}^{*}=q_{M}+1=\frac{N}{2}+M.\label{eq:inner_boundary_indices}
\end{equation}

For the zero-centered symmetric distribution, we set $B=k_{j_+^*}$, so that $-B=k_{j_-^*}$. These charge roots define the inner boundaries enclosing all spin rapidities.

\subsubsection{Local quantum holonomy and branch-resolved fillings}

For each charge root, define the spin sign sum $S_j=\sum_{\alpha=1}^{M}\operatorname{sgn}(k_j-\Lambda_\alpha)$. As $c$ approaches zero, the quasimomentum can be identified with the physical momentum. It must therefore remain continuous across $c=0$, giving $k_j^+=k_j^-$. Comparing the charge BA equation at $c=0^+$ and $c=0^-$ gives the quantum-number shift
\begin{equation}
I_j^{(\mathcal W+1)}-I_j^{(\mathcal W)}=S_j.
\label{eq:yg-cycle-increment}
\end{equation}

We define $r_j=\#\{\alpha:\Lambda_\alpha<k_j\}$ as the number of spin rapidities below $k_j$. Then the sign sum is $S_j=2r_j-M$. Iterating this shift over $\mathcal W$ cycles yields the charge quantum numbers on branch $\mathcal W$:
\begin{equation}
I_j^{(\mathcal W)}=j-\frac{N+1}{2}+\mathcal W(2r_j-M).
\label{eq:YG_IW}
\end{equation}

The change in spacing between neighboring charge quantum numbers depends only on the spin rapidities between their charge roots. Define $d_{i,\mathrm{YG}}^{(\mathcal W)}=I_{i+1}^{(\mathcal W)}-I_i^{(\mathcal W)}-1$ as the number of holes in this interval, and let $\Delta h_{i,\mathrm{YG}}=d_{i,\mathrm{YG}}^{(\mathcal W+1)}-d_{i,\mathrm{YG}}^{(\mathcal W)}$ be its increase over one cycle. If the rapidity interval $(k_i,k_{i+1})$ contains $m_i$ spin roots, then $r_{i+1}-r_i=m_i$. Equation~\eqref{eq:YG_IW} gives $d_{i,\mathrm{YG}}^{(\mathcal W)}=2\mathcal Wm_i$, and hence
$
\Delta h_{i,\mathrm{YG}}=2m_i.
$

Each spin rapidity inserts two additional holes into its enclosing charge interval per cycle; an interval containing no spin rapidity is unchanged, implying that there is no holes in this interval at the zero-interaction crossing. 
Sector-resolved fillings follow from the same counting rule. For a sector with $\Omega$ available charge Bethe slots, let $\mathcal N_{\mathrm p}$ count occupied slots and $\mathcal N_{\mathrm h}=\Omega-\mathcal N_{\mathrm p}$ count unoccupied slots. The Bethe filling is defined as
\begin{equation}
\vartheta=\frac{\mathcal N_{\mathrm p}}{\Omega}=\frac{\mathcal N_{\mathrm p}}{\mathcal N_{\mathrm p}+\mathcal N_{\mathrm h}},
\label{eq:charge-sector-filling}
\end{equation}
where all counts refer to the same quantum-number sector. Evaluating Eq.~\eqref{eq:YG_IW} at the outer roots $j=1,N$ and the inner boundary roots $j=j_-^*,j_+^*$ gives
\begin{align}
I_Q^-&=-\left(\frac{N-1}{2}+\mathcal WM\right),\qquad I_Q^+=\frac{N-1}{2}+\mathcal WM,\label{eq:IQ_bounds}\\
I_B^-&=-\left[(\mathcal W+1)M-\frac12\right],\qquad I_B^+=(\mathcal W+1)M-\frac12.\label{eq:IB_bounds}
\end{align}

Inside the region $[-B,B]$ containing all spin rapidities, the boundary span contains $\Omega_B=I_B^+-I_B^-+1=2(\mathcal W+1)M$ available BA quantum numbers. The number of occupied roots is $\mathcal N_B=j_+^*-j_-^*+1=2M$. The inner filling is therefore
\begin{equation}
\vartheta_{\mathcal W}^{\mathrm{in}}=\frac{\mathcal N_B}{\Omega_B}=\frac{2M}{2(\mathcal W+1)M}=\frac{1}{\mathcal W+1}.
\label{eq:yg-inner-sector-filling}
\end{equation}

In the outer region without spin rapidities, $B<|k|<Q$, subtracting the inner sector leaves $\Omega_{B,Q}=N-2M$ available states. The number of occupied roots is also $\mathcal N_{B,Q}=N-\mathcal N_B=N-2M$. No holes are generated in this sector, so $\mathcal N_{\mathrm h}^{\mathrm{out}}=0$. For a nonempty outer sector,
\begin{equation}
\vartheta_{\mathcal W}^{\mathrm{out}}=\frac{\mathcal N_{B,Q}}{\Omega_{B,Q}}=1.
\label{eq:yg-outer-sector-filling}
\end{equation}

\subsubsection{Momentum boundaries and the physical root density $\rho(k)$}

In the thermodynamic limit at fixed density $n=N/L$ and polarization $P$, substitute the boundary quantum numbers in Eqs.~\eqref{eq:IQ_bounds} and~\eqref{eq:IB_bounds} into the limiting charge equation~\eqref{eq:YG_charge_limit}. At $c\to0^+$, this gives
\begin{align}
Q_{\mathcal W}(0^+)&=\pi n\left[1+\left(\mathcal W-\frac12\right)(1-P)\right],\label{eq:Q_W_0}\\
B_{\mathcal W}(0^+)&=\frac{\pi n}{2}(2\mathcal W+1)(1-P).\label{eq:B_W_0}
\end{align}

The difference between Eqs.~\eqref{eq:Q_W_0} and~\eqref{eq:B_W_0}, $Q_{\mathcal W}(0^+)-B_{\mathcal W}(0^+)=\pi nP$, shows that the outer-wing width is independent of the cycle number. At fixed density, it depends only on the polarization. In the limit $c\to+\infty$, the charge roots obey $k_j=2\pi I_j^{(\mathcal W)}/L$. Equations~\eqref{eq:IQ_bounds} and~\eqref{eq:IB_bounds} then give the outer and inner momentum boundaries,
$
Q_{\mathcal W}(\infty)=\pi n[1+\mathcal W(1-P)],B_{\mathcal W}(\infty)=\pi n(\mathcal W+1)(1-P).
$

The root density $\rho(k)$ gives the number of occupied roots per unit length and rapidity. For a plateau containing $\mathcal N_{\mathrm{actual}}$ roots over a momentum width $\Delta k$, its height is $\rho=\mathcal N_{\mathrm{actual}}/(L\Delta k)$. On the weakly repulsive side, $c\to0^+$, this relation gives two plateau heights.

\textbf{Inner sector ($|k|<B_{\mathcal W}$).} The interval contains $\mathcal N_B=2M$ roots and has momentum width $2B_{\mathcal W}(0^+)$. Equation~\eqref{eq:B_W_0} gives
\begin{equation}
\rho_{\mathcal W}^{\mathrm{in}}(0^+)=\frac{2M}{L\cdot2B_{\mathcal W}(0^+)}=\frac{n(1-P)}{\pi n(2\mathcal W+1)(1-P)}=\frac{1}{\pi(2\mathcal W+1)}.
\label{eq:YG_rho_in_plateau}
\end{equation}

\textbf{Outer sector ($B_{\mathcal W}<|k|<Q_{\mathcal W}$).} The two wings contain $N-2M$ roots over a combined momentum width $2[Q_{\mathcal W}(0^+)-B_{\mathcal W}(0^+)]$. Using Eqs.~\eqref{eq:Q_W_0} and~\eqref{eq:B_W_0}, with $Q-B=\pi nP=\pi(N-2M)/L$, one obtains
\begin{equation}
\rho_{\mathcal W}^{\mathrm{out}}(0^+)=\frac{N-2M}{L\cdot2[\pi(N-2M)/L]}=\frac{1}{2\pi}.
\label{eq:YG_rho_out_plateau}
\end{equation}

Combining Eqs.~\eqref{eq:YG_rho_in_plateau} and~\eqref{eq:YG_rho_out_plateau}, the root density on branch $\mathcal W$ at $c\to0^+$ is
\begin{equation}
\rho_{\mathcal W}(k;0^+)=\begin{cases}
\dfrac{1}{2\pi(\mathcal W+1/2)}, & |k|<B_{\mathcal W}(0^+),\\[6pt]
\dfrac{1}{2\pi}, & B_{\mathcal W}(0^+)<|k|<Q_{\mathcal W}(0^+).
\end{cases}
\label{eq:YG_rho}
\end{equation}

\subsubsection{Algebraic relation between the discrete filling $\vartheta$  and the physical root density $\rho(k)$}

\textbf{Inner-sector ($|k|<B_{\mathcal W}$) density map.} The right boundary is given by the charge root $j=j_+^*$ defined in Eq.~\eqref{eq:inner_boundary_indices}, with $k_{j_+^*}(0^+)=B_{\mathcal W}(0^+)$. All $M$ spin rapidities lie below this boundary, so the sign sum is $\sum_{\alpha=1}^{M}\operatorname{sgn}(k_{j_+^*}-\Lambda_\alpha)=M$. Equation~\eqref{eq:YG_charge_limit} becomes
\begin{equation}
\frac{k_{j_+^*}L}{2\pi}=I_{j_+^*}^{(\mathcal W)}-\frac12\sum_{\alpha=1}^{M}1=I_B^+-\frac M2.
\label{eq:YG_inner_edge_charge}
\end{equation}

Using $\mathcal N_B=2M$ occupied roots over the width $2B_{\mathcal W}(0^+)$, Eq.~\eqref{eq:YG_inner_edge_charge} gives the inverse sector-averaged density
\begin{equation}
\rho_{\mathrm{in}}^{-1}=\frac{L\cdot2B_{\mathcal W}(0^+)}{2M}=\frac{2\pi}{M}\left(I_B^+-\frac M2\right)=\pi\frac{2I_B^+-M}{M}.
\label{eq:rho_in_inverse}
\end{equation}

The same sector contains $\Omega_B=I_B^+-I_B^-+1=2I_B^++1$ available BA states, so
\begin{equation}
\vartheta_{\mathrm{in}}^{-1}=\frac{\Omega_B}{\mathcal N_B}=\frac{2I_B^++1}{2M}\quad\Longrightarrow\quad 2I_B^+=2M\vartheta_{\mathrm{in}}^{-1}-1.
\label{eq:YG_inner_filling_boundary}
\end{equation}

Eliminating $I_B^+$ between Eqs.~\eqref{eq:rho_in_inverse} and~\eqref{eq:YG_inner_filling_boundary} gives the finite-size relation between $\rho$ and $\vartheta$:
\begin{equation}
\rho_{\mathrm{in}}^{-1}=\pi\frac{2M\vartheta_{\mathrm{in}}^{-1}-1-M}{M}=\pi\left(2\vartheta_{\mathrm{in}}^{-1}-1-\frac1M\right).
\label{eq:YG_inner_density_finite}
\end{equation}

Taking $M\to\infty$ in Eq.~\eqref{eq:YG_inner_density_finite} removes the correction $1/M$ and gives
\begin{equation}
\rho_{\mathrm{in}}=\frac{1}{\pi(2\vartheta_{\mathrm{in}}^{-1}-1)}.
\label{eq:YG_inner_density_map}
\end{equation}

\textbf{Outer-sector ($B_{\mathcal W}<|k|<Q_{\mathcal W}$) density map.} The rightmost charge root, $j=N$, defines $k_N(0^+)=Q_{\mathcal W}(0^+)$. Evaluating Eq.~\eqref{eq:YG_charge_limit} at this root gives
\begin{equation}
\frac{Q_{\mathcal W}(0^+)L}{2\pi}=I_Q^+-\frac M2.
\label{eq:YG_outer_edge_charge}
\end{equation}

Subtracting Eq.~\eqref{eq:YG_inner_edge_charge} from Eq.~\eqref{eq:YG_outer_edge_charge} gives the width of one outer wing:
\begin{equation}
\frac{[Q_{\mathcal W}(0^+)-B_{\mathcal W}(0^+)]L}{2\pi}=I_Q^+-I_B^+.
\label{eq:YG_outer_wing_width}
\end{equation}

The two wings contain $\mathcal N_{\mathrm{out}}=N-2M$ occupied roots and $\Omega_{\mathrm{out}}=2(I_Q^+-I_B^+)$ available BA states. Hence, $\vartheta_{\mathrm{out}}^{-1}=2(I_Q^+-I_B^+)/(N-2M)$. Using Eq.~\eqref{eq:YG_outer_wing_width}, the inverse sector-averaged density becomes
\begin{equation}
\begin{aligned}
\rho_{\mathrm{out}}^{-1}&=\frac{2L[Q_{\mathcal W}(0^+)-B_{\mathcal W}(0^+)]}{N-2M}\\
&=2\pi\frac{2(I_Q^+-I_B^+)}{N-2M}=2\pi\vartheta_{\mathrm{out}}^{-1}.
\end{aligned}
\label{eq:YG_outer_density_inverse}
\end{equation}

Equation~\eqref{eq:YG_outer_density_inverse} gives
\begin{equation}
\rho_{\mathrm{out}}=\frac{\vartheta_{\mathrm{out}}}{2\pi}.
\label{eq:YG_outer_density_map}
\end{equation}

\subsection{Two-component Bose gas}

\subsubsection{Local Bose--Fermi complementarity}

The charge equation distinguishes the bosonic model from the YG gas. For the two-component $SU(2)$ Bose gas (BG), the logarithmic BA equations are~\cite{Li2003,Oelkers2006}
\begin{align}
k_jL&=2\pi I_j-\sum_{l=1}^{N}\theta_2(k_j-k_l;c)+\sum_{\alpha=1}^{M}\theta_1(k_j-\Lambda_\alpha;c),\label{eq:Bose_BAE_charge}\\
\sum_{j=1}^{N}\theta_1(\Lambda_\alpha-k_j;c)&=2\pi J_\alpha+\sum_{\beta=1}^{M}\theta_2(\Lambda_\alpha-\Lambda_\beta;c).\label{eq:Bose_BAE_spin}
\end{align}

For the logarithmic phase convention used in Eqs.~\eqref{eq:Bose_BAE_charge} and~\eqref{eq:Bose_BAE_spin}, periodic boundary conditions give~\cite{Li2003}
\begin{equation}
I_j\in\mathbb Z+\frac{N-M-1}{2},\qquad
J_\alpha\in\left\{-\frac{N-M-1}{2},-\frac{N-M-1}{2}+1,\ldots,\frac{N-M-1}{2}\right\}.
\label{eq:Bose_parity}
\end{equation}

For the even $N$ and $M$ used in the finite-size calculations, we choose
\begin{equation}
I_j^{(0)}=j-\frac{N+1}{2},\qquad J_\alpha^{(0)}=\alpha-\frac{M+1}{2}.
\label{eq:Bose_centered_blocks}
\end{equation}

An overall shift of the Bethe quantum-number lattice cancels from the differences entering the available-state counts. It therefore leaves the finite-size occupation counting unchanged. At fixed density and polarization, the thermodynamic-limit boundaries are independent of whether an even or odd finite-size sequence is used.
Here the phase convention is again $\theta_\ell(x;c)=2\arctan(2x/(\ell c))$. The spin equation~\eqref{eq:Bose_BAE_spin} has the same form as Eq.~\eqref{eq:YG_BAE_spin} for the YG gas. The charge equation~\eqref{eq:Bose_BAE_charge} contains a direct charge--charge scattering phase, the $\theta_2$ term, and a charge--spin contribution with the opposite sign.

\subsubsection{Boundary quantum numbers and sector-resolved fillings}

In the sign-function limit $c\to0^\pm$, define the charge sign sum $A_j=\sum_{l=1}^{N}\operatorname{sgn}(k_j-k_l)=2j-N-1$. The spin sign sum remains $S_j=2r_j-M$. Matching the momenta across zero interaction, $k_j^+=k_j^-$, in Eq.~\eqref{eq:Bose_BAE_charge} gives $I_j^{(\mathcal W+1)}-I_j^{(\mathcal W)}=A_j-S_j$. Starting from the reference quantum numbers in Eq.~\eqref{eq:Bose_centered_blocks}, after $\mathcal W$ cycles we obtain
\begin{equation}
I_{j,\mathrm B}^{(\mathcal W)}=j-\frac{N+1}{2}+\mathcal W\left[(2j-N-1)-(2r_j-M)\right].
\label{eq:Bose_IW}
\end{equation}

As in the YG gas, the spacing between neighboring quantum numbers depends on the spin rapidities between their charge roots. Let $m_j$ count the spin rapidities in $(k_j,k_{j+1})$, so that $r_{j+1}-r_j=m_j$. Define $d_{j,\mathrm{BG}}^{(\mathcal W)}=I_{j+1,\mathrm B}^{(\mathcal W)}-I_{j,\mathrm B}^{(\mathcal W)}-1$ as the number of holes in this interval. Equation~\eqref{eq:Bose_IW} gives $d_{j,\mathrm{BG}}^{(\mathcal W)}=2\mathcal W(1-m_j)$, and hence
\begin{equation}
\Delta h_{j,\mathrm{BG}}=d_{j,\mathrm{BG}}^{(\mathcal W+1)}-d_{j,\mathrm{BG}}^{(\mathcal W)}=2(1-m_j).
\label{eq:Bose_hole_increment}
\end{equation}
Thus, a charge interval containing no spin rapidity gains two holes per cycle. An interval containing one spin rapidity gains no additional holes.
This difference mainly arises from Pauli exclusion and the ferromagnetic character of the YG gas. Identical-spin fermions cannot occupy the same position and therefore have no contact interaction. Repulsion acts only between different components, so crossing zero interaction generates holes only when opposite-spin particles are present. For bosons, interactions occur between all particles. Owing to their antiferromagnetic character, repulsion between identical-spin particles generates holes when the interaction crosses zero. The repulsive and attractive contributions between opposite-spin particles cancel and generate no holes.

Since the spin BA equation is unchanged, the interlacing pattern and the boundary indices $j_-^*$ and $j_+^*$ remain those defined in Eq.~\eqref{eq:inner_boundary_indices}. Evaluating Eq.~\eqref{eq:Bose_IW} at $j=j_+^*$ gives the positive inner boundary quantum number $I_B^+=M-\frac12+\mathcal W(M-1)$. The inner sector $[-B,B]$ contains $\Omega_B=2M+2\mathcal W(M-1)$ available states and $\mathcal N_B=2M$ occupied roots. The finite-size inner filling differs from the YG value but approaches it in the thermodynamic limit:
\begin{equation}
\vartheta_{B,\mathrm{in}}^{(\mathcal W)}=\frac{\mathcal N_B}{\Omega_B}=\frac{M}{M+\mathcal W(M-1)}\xrightarrow{M\to\infty}\frac{1}{\mathcal W+1}.
\label{eq:Bose_inner_filling_finite}
\end{equation}

In the outer region, $B<|k|\leq Q$, Eq.~\eqref{eq:Bose_IW} gives $I_Q^+=(N-1)/2+\mathcal W(N-1-M)$. A single outer wing contains $\Omega_{B,Q}^{(+)}=I_Q^+-I_B^+=(2\mathcal W+1)(N-2M)/2$ available states and $\mathcal N_{B,Q}^{(+)}=N/2-M$ occupied roots. The outer filling is therefore
\begin{equation}
\vartheta_{B,\mathrm{out}}^{(\mathcal W)}=\frac{\mathcal N_{B,Q}^{(+)}}{\Omega_{B,Q}^{(+)}}=\frac{1}{2\mathcal W+1}.
\label{eq:Bose_outer_filling_finite}
\end{equation}

\subsubsection{Momentum boundaries, physical root density, and the singular collapse}

In the weakly repulsive limit $c\to0^+$, substitute the boundary quantum numbers obtained from Eq.~\eqref{eq:Bose_IW} into the bosonic charge equation~\eqref{eq:Bose_BAE_charge}. Taking the thermodynamic limit at fixed density and polarization gives
\begin{align}
B_{\mathcal W}(0^+)&=\frac{\pi n}{2}(2\mathcal W+1)(1-P),\label{eq:Bose_B_W_0}\\
Q_{\mathcal W}(0^+)&=\pi n\left[1+\left(\mathcal W-\frac12\right)(1+P)\right].\label{eq:Bose_Q_W_0}
\end{align}

Subtracting Eq.~\eqref{eq:Bose_B_W_0} from Eq.~\eqref{eq:Bose_Q_W_0} gives $Q_{\mathcal W}(0^+)-B_{\mathcal W}(0^+)=2\pi\mathcal WnP$. The bosonic outer-wing width grows with both polarization and cycle number, unlike the fixed width in the YG gas.

Following the same method as for the YG gas, we use $\rho=\mathcal N_{\mathrm{actual}}/(L\Delta k)$. With $2M$ roots in the inner sector and $N-2M$ roots in the two outer wings, we obtain
\begin{equation}
\rho_{B,\mathcal W}(k)=\begin{cases}
\dfrac{1}{\pi(2\mathcal W+1)}, & |k|<B_{\mathcal W}(0^+),\\[6pt]
\dfrac{1}{4\pi\mathcal W}, & B_{\mathcal W}(0^+)<|k|<Q_{\mathcal W}(0^+),
\end{cases}\qquad\mathcal W\geq1.
\label{eq:Bose_rho}
\end{equation}

The outer-plateau expression in Eq.~\eqref{eq:Bose_rho} applies only for $\mathcal W\geq1$. On the zeroth branch, $\mathcal W=0$, Eqs.~\eqref{eq:Bose_B_W_0} and~\eqref{eq:Bose_Q_W_0} give $Q_0-B_0=0$. For $P>0$, however, the outer sector still contains $N-2M=NP$ roots. In the limit $c\to0^+$, these roots concentrate at the left and right boundaries. By left--right symmetry, each boundary carries a density weight $nP/2$. The root density is then
\begin{equation}
\rho_{B,0}(k)=\frac{1}{\pi}\mathbf 1_{|k|<B_0}+\frac{nP}{2}\delta(k-B_0)+\frac{nP}{2}\delta(k+B_0).
\label{eq:Bose_rho_zero_branch}
\end{equation}

\subsubsection{Algebraic relation between the discrete filling $\vartheta$ and the physical root density $\rho(k)$}

Following the YG calculation, we use the bosonic charge BA equation~\eqref{eq:Bose_BAE_charge} at $c\to0^+$ to relate the filling $\vartheta$ to the root density $\rho$.

\textbf{Inner-sector ($|k|<B_{\mathcal W}$) density map.} At the right inner boundary, the charge root has index $j=j_+^*$. The charge and spin sign sums satisfy $A_{j_+^*}-S_{j_+^*}=M-1$. Equation~\eqref{eq:Bose_BAE_charge} therefore gives
\begin{equation}
\frac{k_{j_+^*}L}{2\pi}=I_{j_+^*}^{(\mathcal W)}-\frac12(A_{j_+^*}-S_{j_+^*})=I_B^+-\frac{M-1}{2}.
\label{eq:Bose_inner_edge_charge}
\end{equation}

The inner sector contains $\mathcal N_B=2M$ roots over the momentum width $2B_{\mathcal W}(0^+)$. Using Eq.~\eqref{eq:Bose_inner_edge_charge}, the sector-averaged density satisfies
\begin{equation}
\rho_{\mathrm{in}}^{-1}=\frac{L\cdot2B_{\mathcal W}(0^+)}{\mathcal N_B}=\frac{2\pi}{M}\left(I_B^+-\frac{M-1}{2}\right)=\pi\frac{2I_B^+-M+1}{M}.
\label{eq:Bose_inner_density_inverse}
\end{equation}

The BA state count in the same sector is $\Omega_B=2I_B^++1$, giving $\vartheta_{\mathrm{in}}^{-1}=(2I_B^++1)/(2M)$. Eliminating $I_B^+$ from Eq.~\eqref{eq:Bose_inner_density_inverse} gives
\begin{equation}
\rho_{\mathrm{in}}=\frac{1}{\pi(2\vartheta_{\mathrm{in}}^{-1}-1)}.
\label{eq:Bose_inner_density_map}
\end{equation}

\textbf{Outer-sector ($B_{\mathcal W}<|k|<Q_{\mathcal W}$) density map.} At the outer boundary, the charge root has index $j=N$ and satisfies $k_N(0^+)=Q_{\mathcal W}(0^+)$. Here $A_N-S_N=N-1-M$, so Eq.~\eqref{eq:Bose_BAE_charge} gives
\begin{equation}
\frac{Q_{\mathcal W}(0^+)L}{2\pi}=I_Q^+-\frac{N-1-M}{2}.
\label{eq:Bose_outer_edge_charge}
\end{equation}

Subtracting Eq.~\eqref{eq:Bose_inner_edge_charge} from Eq.~\eqref{eq:Bose_outer_edge_charge} gives the width of one outer wing:
\begin{equation}
\frac{[Q_{\mathcal W}(0^+)-B_{\mathcal W}(0^+)]L}{2\pi}=I_Q^+-I_B^+-\frac{N-2M}{2}.
\label{eq:Bose_outer_wing_width}
\end{equation}

The two wings contain $\mathcal N_{\mathrm{out}}=N-2M$ occupied roots and $\Omega_{\mathrm{out}}=2(I_Q^+-I_B^+)$ available BA states. Hence, $\vartheta_{\mathrm{out}}^{-1}=2(I_Q^+-I_B^+)/(N-2M)$. Using Eq.~\eqref{eq:Bose_outer_wing_width} gives
\begin{equation}
\begin{aligned}
\rho_{\mathrm{out}}^{-1}&=\frac{2L[Q_{\mathcal W}(0^+)-B_{\mathcal W}(0^+)]}{N-2M}\\
&=\frac{2\pi[2(I_Q^+-I_B^+)-(N-2M)]}{N-2M}\\
&=2\pi(\vartheta_{\mathrm{out}}^{-1}-1).
\end{aligned}
\label{eq:Bose_outer_density_inverse}
\end{equation}

Equation~\eqref{eq:Bose_outer_density_inverse} gives the bosonic outer-sector map,
\begin{equation}
\rho_{\mathrm{out}}=\frac{1}{2\pi(\vartheta_{\mathrm{out}}^{-1}-1)}.
\label{eq:Bose_outer_density_map}
\end{equation}

\subsection{Finite-size boundaries and polarization dependence}
\label{sec:sm-polarization}

Figure~\ref{fig:sm-polarization} shows three interaction cycles for $N=L=12$ and $M=4,5,6$, corresponding to $P=1/3,1/6,0$. The upper and lower rows show the YG and BG gases, respectively. Compared with the $N=8$, $M=2$ example in Fig.~2 of the main text, these systems contain more charge and spin roots. The three columns show how the central and outer sectors change as the polarization decreases at fixed $N$. The $M=5$ column also illustrates that the counting rules apply to odd spin populations. The parity of $M$ changes the finite-size quantum-number convention, while the thermodynamic fillings derived above have the same form.

\begin{figure}[htbp]
	\centering
	\includegraphics[width=0.95\textwidth]{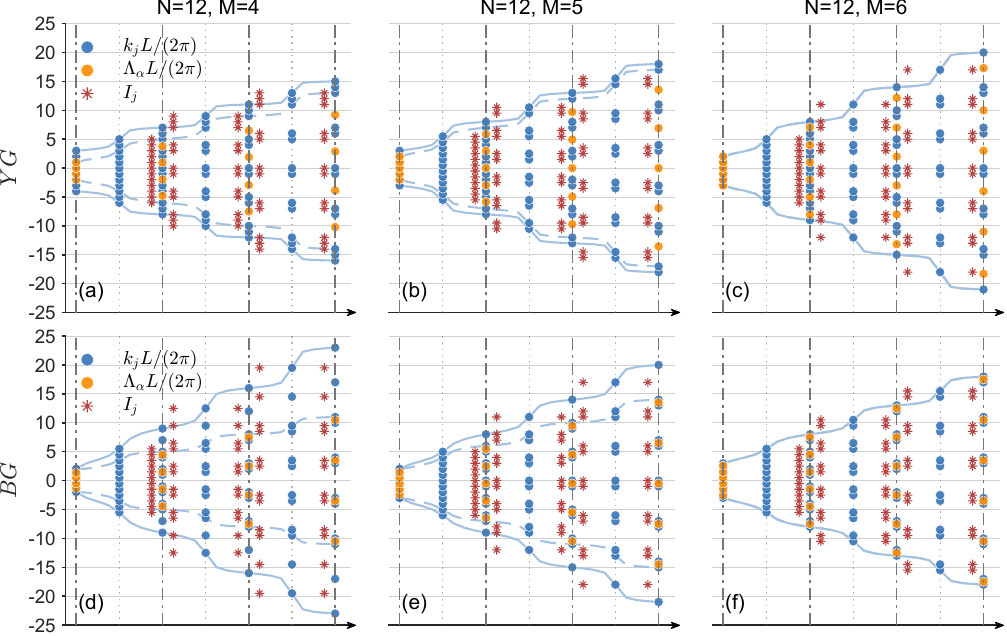}
	\caption{\textbf{Polarization dependence of finite-size Bethe-root evolution.}
		\textbf{(a)--(c)} YG gas; \textbf{(d)--(f)} two-component Bose gas (BG).
		All systems have $N=L=12$; columns correspond to $M=4,5,6$ and $P=1/3,1/6,0$.
		Blue circles show $k_jL/(2\pi)$, orange circles show $\Lambda_\alpha L/(2\pi)$ at weak coupling, and red stars show $I_j$ across the zero crossings. Blue solid and dashed curves connect the outer and inner charge-edge roots, respectively. Dash-dotted and dotted vertical lines mark zero coupling and infinity. At $P=0$, the inner and outer charge-edge roots coincide.}
\label{fig:sm-polarization}
\end{figure}

For inversion-symmetric finite systems, the positive outer boundary is the largest charge root, and the positive inner boundary is the last root in the central $2M$-root sector. Using the boundary indices in Eq.~\eqref{eq:inner_boundary_indices}, we define
\begin{equation}
Q_{\mathcal W,N}(c)=k_N(c),\qquad
B_{\mathcal W,N}(c)=k_{j_+^*}(c),\qquad j_+^*=\frac N2+M.
\label{eq:sm-finite-boundary-roots}
\end{equation}
Their attached quantum numbers are $I_Q^+=I_N$ and $I_B^+=I_{j_+^*}$. Evaluating the charge BA equations at these roots gives the finite-size boundaries. For the centered even-$N$, even-$M$ convention used above, their shifts from the thermodynamic boundaries are listed in Table~\ref{tab:sm-boundary-shifts}.

\begin{table}[htbp]
\centering
\caption{Finite-size shifts of the positive boundary roots at fixed density and cycle number in the centered even-$N$, even-$M$ convention. The thermodynamic boundaries are denoted by $B_{\mathcal W}$ and $Q_{\mathcal W}$.}
\begin{tabular}{c|cc}
 & $B_{\mathcal W,N}-B_{\mathcal W}$ & $Q_{\mathcal W,N}-Q_{\mathcal W}$\\ \hline
YG, $c\to0^+$ & $-\pi/L$ & $-\pi/L$\\
BG, $c\to0^+$ & $-2\pi\mathcal W/L$ & $-2\pi\mathcal W/L$\\
YG, $c\to+\infty$ & $-\pi/L$ & $-\pi/L$\\
BG, $c\to+\infty$ & $-(2\mathcal W+1)\pi/L$ & $-(2\mathcal W+1)\pi/L$
\end{tabular}
\label{tab:sm-boundary-shifts}
\end{table}

At $c\to0^+$, Eqs.~\eqref{eq:B_W_0} and~\eqref{eq:Bose_B_W_0} give the same inner boundary in both models, $B_{\mathcal W}=\pi n(2\mathcal W+1)(1-P)/2$. Decreasing $P$ therefore moves this boundary outward. The central sector contains $2M$ charge roots, and the outer sectors contain the remaining $N-2M$ roots. The outer-wing widths follow from Eqs.~\eqref{eq:Q_W_0} and~\eqref{eq:Bose_Q_W_0}: $Q_{\mathcal W}^{\mathrm{YG}}-B_{\mathcal W}=\pi nP$, while $Q_{\mathcal W}^{\mathrm{BG}}-B_{\mathcal W}=2\pi n\mathcal WP$. For $\mathcal W\geq1$, decreasing $P$ expands the full charge support in the YG gas and contracts it in the BG gas, even though the inner sector expands in both models. These opposite motions are visible across the columns of Fig.~\ref{fig:sm-polarization}. On the initial branch, $Q_0^{\mathrm{YG}}=\pi n(1+P)/2$ and $Q_0^{\mathrm{BG}}=B_0=\pi n(1-P)/2$.

At $c\to+\infty$, the charge roots obey $k_j=2\pi I_j^{(\mathcal W)}/L$. Substitution of Eqs.~\eqref{eq:YG_IW} and~\eqref{eq:Bose_IW} gives the thermodynamic boundaries
\begin{equation}
\begin{aligned}
B_{\mathcal W}^{\mathrm{YG}}(\infty)
&=B_{\mathcal W}^{\mathrm{BG}}(\infty)=\pi n(\mathcal W+1)(1-P),\\
Q_{\mathcal W}^{\mathrm{YG}}(\infty)&=\pi n[1+\mathcal W(1-P)],\\
Q_{\mathcal W}^{\mathrm{BG}}(\infty)&=\pi n[1+\mathcal W(1+P)].
\end{aligned}
\label{eq:sm-strong-boundaries}
\end{equation}
For $\mathcal W\geq1$, these expressions give the same polarization trends as the weak-coupling limits. At $M=6$, $P=0$, all charge roots belong to the central sector, so the two boundary roots coincide. In the thermodynamic limit, both models have $B_{\mathcal W}(0^+)=Q_{\mathcal W}(0^+)=\pi n(2\mathcal W+1)/2$ and $B_{\mathcal W}(\infty)=Q_{\mathcal W}(\infty)=\pi n(\mathcal W+1)$.
\FloatBarrier

\section{One-body correlations and magnetic-field mapping}
\label{sec:sm-correlations}

Section~\ref{sec:sm-counting} gives the weakly repulsive root distributions after $\mathcal W$ interaction cycles, with momentum boundaries $B_{\mathcal W}$ and $Q_{\mathcal W}$. This section Fourier transforms these distributions, derives the beating envelopes, and relates their wavelengths to the polarization and the applied Zeeman field.

\subsection{Amplitude--phase decomposition of two sinusoidal components}

The Fourier transform of a two-plateau distribution contains two sinusoidal components. Write a general two-frequency signal as $f(x)=C_1\sin(Qx)+C_2\sin(Bx)$. Define $k_+=(Q+B)/2$ and $k_-=(Q-B)/2$. Using the angle-addition formulas and collecting the coefficients of $\sin(k_+x)$ and $\cos(k_+x)$ gives
\begin{equation}
\begin{aligned}
f(x)&=C_1[\sin(k_+x)\cos(k_-x)+\cos(k_+x)\sin(k_-x)]\\
&\quad+C_2[\sin(k_+x)\cos(k_-x)-\cos(k_+x)\sin(k_-x)]\\
&=[(C_1+C_2)\cos(k_-x)]\sin(k_+x)+[(C_1-C_2)\sin(k_-x)]\cos(k_+x).
\end{aligned}
\label{eq:f_x_expansion}
\end{equation}

For $X\sin\theta+Y\cos\theta=R\sin(\theta+\phi)$, the amplitude satisfies $R^2=X^2+Y^2$. Identifying the coefficients in Eq.~\eqref{eq:f_x_expansion} gives
\begin{equation}
\begin{aligned}
R^2(x)&=(C_1+C_2)^2\cos^2(k_-x)+(C_1-C_2)^2\sin^2(k_-x)\\
&=C_1^2+C_2^2+2C_1C_2\cos(2k_-x).
\end{aligned}
\label{eq:envelope_R_squared}
\end{equation}

Since $2k_-x=(Q-B)x$, the envelope and phase shift are
\begin{align}
R(x)&=|C_1|\sqrt{1+\left(\frac{C_2}{C_1}\right)^2+2\frac{C_2}{C_1}\cos[(Q-B)x]},\label{eq:envelope_R}\\
\phi(x)&=\arctan\left[\frac{C_1-C_2}{C_1+C_2}\tan\left(\frac{Q-B}{2}x\right)\right].\label{eq:phase_phi}
\end{align}

The two-frequency signal can therefore be written as $f(x)=R(x)\sin[(Q+B)x/2+\phi(x)]$.

\subsection{Correlation function and weak-polarization expansion for the Yang--Gaudin gas}

At $c\to0^+$, the physical momentum distribution is the charge-root density. Substituting Eq.~\eqref{eq:YG_rho} into $g_{\mathrm{YG},\mathcal W}^{(1)}(x)=n^{-1}\int_{-Q_{\mathcal W}^{\mathrm{YG}}}^{Q_{\mathcal W}^{\mathrm{YG}}}\rho(k)e^{ikx}\,\mathrm dk$ gives
\begin{equation}
g_{\mathrm{YG},\mathcal W}^{(1)}(x)=\frac{1}{\pi nx}\left[\sin(Q_{\mathcal W}^{\mathrm{YG}}x)+\frac{1-2\mathcal W}{2\mathcal W+1}\sin(B_{\mathcal W}^{\mathrm{YG}}x)\right].
\label{eq:YG_G1}
\end{equation}

Set $A=(2\mathcal W-1)/(2\mathcal W+1)$. The two sinusoidal coefficients in Eq.~\eqref{eq:YG_G1} are then $C_1=1$ and $C_2=-A$. Substitution into Eqs.~\eqref{eq:envelope_R} and~\eqref{eq:phase_phi} gives
\begin{equation}
g_{\mathrm{YG},\mathcal W}^{(1)}(x)=\frac{R_{\mathrm{YG}}(x)}{\pi nx}\sin\left[\frac{Q_{\mathcal W}^{\mathrm{YG}}+B_{\mathcal W}^{\mathrm{YG}}}{2}x+\phi_{\mathrm{YG}}(x)\right],
\label{eq:YG_G1_amplitude_phase}
\end{equation}
where the envelope and phase shift are
\begin{align}
R_{\mathrm{YG}}(x)&=\sqrt{1+A^2-2A\cos[(Q_{\mathcal W}^{\mathrm{YG}}-B_{\mathcal W}^{\mathrm{YG}})x]},\label{eq:YG_envelope}\\
\phi_{\mathrm{YG}}(x)&=\arctan\left[2\mathcal W\tan\left(\frac{Q_{\mathcal W}^{\mathrm{YG}}-B_{\mathcal W}^{\mathrm{YG}}}{2}x\right)\right].\label{eq:YG_phase}
\end{align}

Here $(C_1-C_2)/(C_1+C_2)=(1+A)/(1-A)=2\mathcal W$.

\subsection{Correlation function and weak-polarization expansion for the two-component Bose gas}

For $\mathcal W\geq1$, integrating the weak-coupling root density in Eq.~\eqref{eq:Bose_rho} gives
\begin{equation}
\begin{aligned}
g_{\mathrm{BG},\mathcal W}^{(1)}(x)&=\frac{1}{\pi nx}\left[\frac{\sin(Q_{\mathcal W}^{\mathrm{BG}}x)}{2\mathcal W}+\frac{2\mathcal W-1}{2\mathcal W(2\mathcal W+1)}\sin(B_{\mathcal W}^{\mathrm{BG}}x)\right]\\
&=\frac{1}{2\mathcal W\pi nx}\left[\sin(Q_{\mathcal W}^{\mathrm{BG}}x)+A\sin(B_{\mathcal W}^{\mathrm{BG}}x)\right].
\end{aligned}
\label{eq:BG_G1}
\end{equation}

Here the two sinusoidal coefficients are $C_1=1$ and $C_2=A$. Using Eqs.~\eqref{eq:envelope_R} and~\eqref{eq:phase_phi}, we obtain
\begin{equation}
g_{\mathrm{BG},\mathcal W}^{(1)}(x)=\frac{R_{\mathrm{BG}}(x)}{2\mathcal W\pi nx}\sin\left[\frac{Q_{\mathcal W}^{\mathrm{BG}}+B_{\mathcal W}^{\mathrm{BG}}}{2}x+\phi_{\mathrm{BG}}(x)\right],
\label{eq:BG_G1_amplitude_phase}
\end{equation}
with
\begin{align}
R_{\mathrm{BG}}(x)&=\sqrt{1+A^2+2A\cos[(Q_{\mathcal W}^{\mathrm{BG}}-B_{\mathcal W}^{\mathrm{BG}})x]},\label{eq:BG_envelope}\\
\phi_{\mathrm{BG}}(x)&=\arctan\left[\frac{1}{2\mathcal W}\tan\left(\frac{Q_{\mathcal W}^{\mathrm{BG}}-B_{\mathcal W}^{\mathrm{BG}}}{2}x\right)\right].\label{eq:BG_phase}
\end{align}

On the unpumped branch, $\mathcal W=0$, the outer-wing width vanishes and the root density is given by Eq.~\eqref{eq:Bose_rho_zero_branch}. Evaluating the correlation function separately gives
\begin{equation}
g_{\mathrm{BG},0}^{(1)}(x)=\frac{2\sin(B_0x)}{\pi nx}+P\cos(B_0x),\qquad B_0=\frac{\pi n}{2}(1-P).
\label{eq:BG_G1_zero_branch}
\end{equation}

The first term comes from the continuous root distribution in the inner region, and the second comes from the two boundary points.

\subsection{Relation between spin polarization and the applied magnetic field}

In the weakly repulsive limit, the modulation wave number of the correlation envelope is set by the boundary separation, $k_{\mathrm{beat}}=Q-B$. The corresponding beat wavelength is $\lambda_{\mathrm{beat}}=2\pi/k_{\mathrm{beat}}$. Define the magnetization density as $s^z=nP/2$. Equations~\eqref{eq:Q_W_0}, \eqref{eq:B_W_0}, \eqref{eq:Bose_B_W_0}, and~\eqref{eq:Bose_Q_W_0} give
\begin{align}
k_{\mathrm{beat}}^{\mathrm{YG}}&=\pi nP=2\pi s^z,\label{eq:YG_beat_magnetization}\\
k_{\mathrm{beat}}^{\mathrm{BG}}&=2\pi\mathcal WnP=4\pi\mathcal Ws^z,\qquad\mathcal W\geq1.\label{eq:BG_beat_magnetization}
\end{align}

Thus, when the density and cycle number are known, the beat wavelength determines the polarization and magnetization density.

To relate this measurement to the magnetic field, let $E_{\mathcal W}(P)$ denote the energy density at fixed density and branch index, excluding the Zeeman term. With the Zeeman convention in the Hamiltonian, the total energy density is
\begin{equation}
\mathcal E_{\mathrm{tot}}(P)=E_{\mathcal W}(P)-Hs^z=E_{\mathcal W}(P)-\frac{HnP}{2}.
\label{eq:total_energy_zeeman}
\end{equation}

The field conjugate to the magnetization density on this branch is defined as
\begin{equation}
H_{\mathcal W}(P)\equiv\left(\frac{\partial E_{\mathcal W}}{\partial s^z}\right)_{n,\mathcal W}=\frac{2}{n}\left(\frac{\partial E_{\mathcal W}}{\partial P}\right)_{n,\mathcal W}.
\label{eq:H_P_relation}
\end{equation}

If the system can adjust its spin populations and establish a stable magnetic response on this branch, stationarity of Eq.~\eqref{eq:total_energy_zeeman} gives $H=H_{\mathcal W}(P)$. The polarization--field relation then connects the beat measurement to the applied field.

\subsubsection{Yang--Gaudin Fermi gas}

On the weakly repulsive side, the kinetic-energy density follows by integrating $k^2$ against the root density in Eq.~\eqref{eq:YG_rho}. In units of $\hbar^2/(2m)=1$,
\begin{equation}
\begin{aligned}
E_{\mathcal W}^{\mathrm{YG}}(P)&=\int_{-Q_{\mathcal W}^{\mathrm{YG}}}^{Q_{\mathcal W}^{\mathrm{YG}}}k^2\rho_{\mathcal W}^{\mathrm{YG}}(k)\,\mathrm dk\\
&=\frac{(Q_{\mathcal W}^{\mathrm{YG}})^3}{3\pi}+\frac{1-2\mathcal W}{3\pi(2\mathcal W+1)}(B_{\mathcal W}^{\mathrm{YG}})^3.
\end{aligned}
\label{eq:YG_energy_weak}
\end{equation}

Differentiation with respect to $P$ gives
\[
\frac{\partial E_{\mathcal W}^{\mathrm{YG}}}{\partial P}=\frac{\partial E_{\mathcal W}^{\mathrm{YG}}}{\partial Q_{\mathcal W}^{\mathrm{YG}}}\frac{\partial Q_{\mathcal W}^{\mathrm{YG}}}{\partial P}+\frac{\partial E_{\mathcal W}^{\mathrm{YG}}}{\partial B_{\mathcal W}^{\mathrm{YG}}}\frac{\partial B_{\mathcal W}^{\mathrm{YG}}}{\partial P}.
\]

From Eqs.~\eqref{eq:Q_W_0} and~\eqref{eq:B_W_0}, the boundary derivatives are $\partial Q_{\mathcal W}^{\mathrm{YG}}/\partial P=-\pi n(2\mathcal W-1)/2$ and $\partial B_{\mathcal W}^{\mathrm{YG}}/\partial P=-\pi n(2\mathcal W+1)/2$. Substituting these derivatives into Eq.~\eqref{eq:H_P_relation} yields
\begin{equation}
\begin{aligned}
H_{\mathrm{YG}}(P)&=(2\mathcal W-1)\left[(B_{\mathcal W}^{\mathrm{YG}})^2-(Q_{\mathcal W}^{\mathrm{YG}})^2\right]\\
&=\pi^2n^2(2\mathcal W-1)\left[2\mathcal WP^2-(2\mathcal W+1)P\right].
\end{aligned}
\label{eq:H_YG}
\end{equation}

On the ground-state branch, $\mathcal W=0$, Eq.~\eqref{eq:H_YG} reduces to $H=\pi^2n^2P$.

\subsubsection{Two-component Bose gas}

For $\mathcal W\geq1$, the root density in Eq.~\eqref{eq:Bose_rho} gives the kinetic-energy density
\begin{equation}
\begin{aligned}
E_{\mathcal W}^{\mathrm{BG}}(P)&=\int_{-Q_{\mathcal W}^{\mathrm{BG}}}^{Q_{\mathcal W}^{\mathrm{BG}}}k^2\rho_{\mathcal W}^{\mathrm{BG}}(k)\,\mathrm dk\\
&=\frac{(Q_{\mathcal W}^{\mathrm{BG}})^3}{6\pi\mathcal W}+\frac{2\mathcal W-1}{6\pi\mathcal W(2\mathcal W+1)}(B_{\mathcal W}^{\mathrm{BG}})^3.
\end{aligned}
\label{eq:BG_energy_weak}
\end{equation}

Equations~\eqref{eq:Bose_B_W_0} and~\eqref{eq:Bose_Q_W_0} give $\partial Q_{\mathcal W}^{\mathrm{BG}}/\partial P=\pi n(2\mathcal W-1)/2$ and $\partial B_{\mathcal W}^{\mathrm{BG}}/\partial P=-\pi n(2\mathcal W+1)/2$. The chain rule and Eq.~\eqref{eq:H_P_relation} then give
\begin{equation}
\begin{aligned}
H_{\mathrm{BG}}(P)&=\frac{2\mathcal W-1}{2\mathcal W}\left[(Q_{\mathcal W}^{\mathrm{BG}})^2-(B_{\mathcal W}^{\mathrm{BG}})^2\right]\\
&=\pi^2n^2(2\mathcal W-1)\left[(2\mathcal W+1)P-P^2\right].
\end{aligned}
\label{eq:H_Bose}
\end{equation}

The branch $\mathcal W=0$ requires separate treatment: the outer-wing width vanishes, while its root weight collapses into point masses at $k=\pm B_0$. Applying the same calculation to Eq.~\eqref{eq:Bose_rho_zero_branch} gives $H_{\mathrm{BG},0}(P)=\pi^2n^2(P^2-P)$.

\subsection{One-body correlations in the hard-core limit}
\label{sec:sm-hard-core-correlations}

At infinite repulsion $c\to\infty$, Eq.~(28) of Ref.~\cite{Patu2019}
gives the spin-up one-body correlation function as
\begin{equation}
	\begin{aligned}
		G_{\uparrow}(x)
		&=\det\!\left[I+\widetilde{\gamma}\hat v_{\uparrow}+\hat R_{\uparrow}\right]
		-\det\!\left[I+\widetilde{\gamma}\hat v_{\uparrow}\right],\\
		\widetilde{\gamma}
		&=\frac{\gamma-\exp[\mathrm{i}\pi\kappa\,\operatorname{sgn}(x)]}{2}.
	\end{aligned}
	\label{eq:sm-hard-core-source}
\end{equation}
Here $\gamma=n/n_{\uparrow}$ is the ratio of the total particle density
$n=n_{\uparrow}+n_{\downarrow}$ to the spin-up density $n_{\uparrow}$.

At $T=0$, we use the charge filling
$\vartheta_{\mathcal W}(k)=2\pi\rho_{\mathcal W}(k)$ from the
thermodynamic-limit calculation for cycle $\mathcal W$.
The index $\beta=\uparrow,\downarrow$ denotes the spin-up and spin-down
components, respectively. At polarization $P$, the spin-incoherent
average assigns each component the weight $p_\beta=n_\beta/n$, with
\begin{equation}
	\begin{aligned}
		p_{\uparrow,\downarrow}&=\frac{1\pm P}{2},&
		\vartheta_\beta(k)&=p_\beta\vartheta_{\mathcal W}(k),\\[2pt]
		\gamma_\beta&=\frac{n}{n_\beta}=\frac{1}{p_\beta},&
		\widetilde{\gamma}_\beta
		&=\frac{\gamma_\beta-\exp[\mathrm{i}\pi\kappa\,\operatorname{sgn}(x)]}{2}.
	\end{aligned}
	\label{eq:sm-hard-core-weights}
\end{equation}
In Eq.~\eqref{eq:sm-hard-core-source}, $\gamma=\gamma_\uparrow$ and
$\widetilde{\gamma}=\widetilde{\gamma}_\uparrow$.

Using $\vartheta_{\mathcal W}$ in the kernels of Eqs.~(25) and (26)
of Ref.~\cite{Patu2019} gives the charge kernels
\begin{equation}
	\begin{aligned}
		v_c(k,k')
		&=-2\sqrt{\vartheta_{\mathcal W}(k)\vartheta_{\mathcal W}(k')}\,
		\frac{\sin[(k-k')|x|/2]}{\pi(k-k')},\\
		R_c(k,k')
		&=\frac{\sqrt{\vartheta_{\mathcal W}(k)\vartheta_{\mathcal W}(k')}}{2\pi}\,
		e^{-\mathrm{i}(k+k')x/2}.
	\end{aligned}
	\label{eq:sm-hard-core-kernels}
\end{equation}
The operators act on the momentum axis with integration measure
$\mathrm{d}k'$. Both component kernels contain the factor
$\sqrt{\vartheta_\beta(k)\vartheta_\beta(k')}$, which gives
$\hat v_\beta=p_\beta\hat v_c$ and $\hat R_\beta=p_\beta\hat R_c$.
The coefficient $a_\beta$ of $\hat v_c$ is defined by
$\widetilde{\gamma}_\beta\hat v_\beta=a_\beta\hat v_c$. For $x\ne0$,
\begin{equation}
	\begin{aligned}
		a_\beta
		&=p_\beta\widetilde{\gamma}_\beta
		=\frac{\widetilde{\gamma}_\beta}{\gamma_\beta}
		=\frac{1-p_\beta e^{\mathrm{i}\pi\kappa\,\operatorname{sgn}(x)}}{2}\\[2pt]
		&=\begin{cases}
			(1-p_\beta)/2, & \kappa=0\quad\text{(Yang--Gaudin Fermi gas)},\\
			(1+p_\beta)/2, & \kappa=1\quad\text{(two-component Bose gas)}.
		\end{cases}
	\end{aligned}
	\label{eq:sm-hard-core-coefficient}
\end{equation}
The correlation function for component $\beta$ then takes the form
\begin{equation}
	\begin{aligned}
		G_\beta(x)
		&=\langle\hat\Psi_\beta^\dagger(x)\hat\Psi_\beta(0)\rangle\\
		&=\det\!\left[I+a_\beta\hat v_c+p_\beta\hat R_c\right]
		-\det\!\left[I+a_\beta\hat v_c\right].
	\end{aligned}
	\label{eq:sm-hard-core-component}
\end{equation}
The normalized correlation function is
$g^{(1)}_{\mathcal W}(x,\infty)=n^{-1}\sum_\beta G_\beta(x)$.

\section{Thermodynamic limit and GHD evolution}\label{sec:sm-ghd}

At finite size, the topological cycle is encoded in the rearrangement of discrete Bethe quantum numbers. This section identifies the macrostates to which these configurations converge in the thermodynamic limit. We replace the discrete charge and spin roots by their root densities and filling functions and use the thermodynamic Bethe equations to derive the sector-dependent occupation rules at the noninteracting crossings. Generalized hydrodynamics (GHD) is then used to describe the Euler-scale evolution along portions of the protocol where the scattering data vary smoothly with the coupling.

\subsection{From discrete roots to thermodynamic densities}

Let $L,N\to\infty$ at fixed density $n=N/L$. The discrete charge and spin rapidities then form continuous root distributions. An extensive conserved charge $\hat{Q}_{j}=\int\mathrm{d}x\,\hat{q}_{j}(x)$ acts additively on a Bethe eigenstate and is specified by its bare one-particle eigenvalues~\cite{YangYang1969,GuanRMP2013}.

We label the charge and auxiliary spin sectors by $a,b\in\{\mathrm{c},\mathrm{s}\}$, with rapidities $\lambda_{\mathrm{c}}=k$ and $\lambda_{\mathrm{s}}=\Lambda$. In the charge sector, the bare momentum and energy are $p_{\mathrm{c}}(k)=\hbar k$ and $e_{\mathrm{c}}(k)=\hbar^{2}k^{2}/(2m)$. Auxiliary spin roots carry no bare momentum or energy, so that $p_{\mathrm{s}}=e_{\mathrm{s}}=0$; their motion is generated through dressing by the coupled charge sector.

For species $a$, let $\rho_{a}(\lambda)$ denote the particle root density and $\rho_{a}^{\mathrm{t}}(\lambda)$ the total density of available Bethe states. We use $\rho_{\mathrm{c}}(k)=\rho(k)$ and $\rho_{\mathrm{s}}(\Lambda)=\sigma(\Lambda)$, with analogous notation for the total densities. The local filling functions are
\begin{equation}
\vartheta_{\rho}(k)=\frac{\rho(k)}{\rho^{\mathrm{t}}(k)},\qquad\vartheta_{\sigma}(\Lambda)=\frac{\sigma(\Lambda)}{\sigma^{\mathrm{t}}(\Lambda)}.\label{eq:appC-fillings}
\end{equation}
It is worth noting that \(\vartheta_{\rho}(k)\) here differs from the occupation number $\vartheta(k)$ defined in (\ref{eq:charge-sector-filling}).
They can be equivalent at the zero-interaction crossing.

At finite size, Eq.~\eqref{eq:charge-sector-filling} gives the fraction of Bethe quantum numbers occupied in a rapidity interval $A$. In the thermodynamic limit, the occupied and total state counts per unit length approach the integrals of $\rho(k)$ and $\rho^{\mathrm{t}}(k)$ over $A$, respectively. Their ratio is a weighted average of the local filling $\vartheta_\rho(k)$ over $A$.
\[
\lim_{L\to\infty}\frac{\mathcal N_{\mathrm p}(A)}{\Omega(A)}
=
\frac{\int_A \rho(k)\,\mathrm{d}k}{\int_A \rho^{\mathrm{t}}(k)\,\mathrm{d}k}
=
\frac{\int_A \vartheta_\rho(k)\rho^{\mathrm{t}}(k)\,\mathrm{d}k}
     {\int_A \rho^{\mathrm{t}}(k)\,\mathrm{d}k}.
\]

In the limit $c\to0^+$, $\rho(k)$ and $\rho^{\mathrm{t}}(k)$ are constant within each sector. If $A$ lies within a single sector, let $\rho_A$ and $\rho_A^{\mathrm{t}}$ denote these values. The interval width $\Delta k$ cancels from the ratio, so the limiting discrete filling equals the local filling throughout $A$.
\[
\frac{\int_A \rho(k)\,\mathrm{d}k}{\int_A \rho^{\mathrm{t}}(k)\,\mathrm{d}k}
=
\frac{\rho_A\,\Delta k}{\rho_A^{\mathrm{t}}\,\Delta k}
=
\frac{\rho_A}{\rho_A^{\mathrm{t}}}
=
\vartheta_\rho(k),\qquad k\in A.
\]

Below, we calculate the root densities and filling functions in the thermodynamic limit.

The relevant supports are $k\in[-Q,Q]$ and $\Lambda\in[-B,B]$. The thermodynamic Bethe equations read
\begin{equation}
\rho_{a}^{\mathrm{t}}(\lambda)=\frac{p_{a}'(\lambda)}{2\pi\hbar}+\sum_{b}\int\mathrm{d}\mu\,\mathcal{K}_{ab}(\lambda-\mu;c)\rho_{b}(\mu),\label{eq:appC-TBA_equations}
\end{equation}

where the kernel matrix includes the model- and branch-dependent scattering signs. With $s=\operatorname{sgn}(c)$, the matrices are
\begin{equation}
\begin{aligned}
\mathcal K_{\mathrm{YG}}(u;c)&=\begin{pmatrix}0&s\varphi_1(u;c)\\\varphi_1(u;c)&-\varphi_2(u;c)\end{pmatrix},\\[4pt]
\mathcal K_{\mathrm{BG}}(u;c)&=\begin{pmatrix}s\varphi_2(u;c)&-s\varphi_1(u;c)\\\varphi_1(u;c)&-\varphi_2(u;c)\end{pmatrix},
\end{aligned}
\label{eq:sm-kernel-matrices}
\end{equation}

where
\begin{equation}
\varphi_{\ell}(x;c)=\frac{s}{2\pi}\partial_x\theta_\ell(x;c)=\frac{1}{2\pi}\frac{\ell|c|}{(\ell|c|/2)^{2}+x^{2}},\qquad\lim_{c\to0^{\pm}}\varphi_{\ell}(x;c)=\delta(x).\label{eq:appC-kernel}
\end{equation}

Below, subscripts $+$ and $-$ refer to the one-sided limits $c\to0^{+}$ and $c\to0^{-}$, respectively.

\subsection{Yang--Gaudin filling recursion}

On the repulsive side $(c>0)$, retaining only real first-level spin rapidities, the thermodynamic state-density equations for the Yang--Gaudin gas are
\begin{align}
\rho_{+}^{\mathrm{t}}(k) & =\frac{1}{2\pi}+\int_{-B}^{B}\varphi_{1}(k-\Lambda)\sigma_{+}(\Lambda)\,\mathrm{d}\Lambda,\label{eq:TBA_YG_rep_charge}\\
\sigma_{+}^{\mathrm{t}}(\Lambda) & =\int_{-Q}^{Q}\varphi_{1}(\Lambda-k)\rho_{+}(k)\,\mathrm{d}k-\int_{-B}^{B}\varphi_{2}(\Lambda-\Lambda')\sigma_{+}(\Lambda')\,\mathrm{d}\Lambda'.\label{eq:TBA_YG_rep_spin}
\end{align}

Within the adiabatically continued real-root branch considered here, the formation of bound pairs is excluded on the attractive side $(c<0)$. The charge--spin contribution to the charge counting equation then changes sign,
\begin{equation}
\rho_{-}^{\mathrm{t}}(k)=\frac{1}{2\pi}-\int_{-B}^{B}\varphi_{1}(k-\Lambda)\sigma_{-}(\Lambda)\,\mathrm{d}\Lambda,\label{eq:TBA_YG_att_charge}
\end{equation}

whereas the spin equation retains the form of Eq. \eqref{eq:TBA_YG_rep_spin}. In the limit $c\to0^{\pm}$, the convolution kernels approach delta functions and the integral equations become local. On either side of the crossing, the spin equation reduces to
\begin{equation}
\sigma_{\pm}^{\mathrm{t}}(\Lambda)=\rho_{\pm}(\Lambda)-\sigma_{\pm}(\Lambda).\label{eq:appC-spin-local}
\end{equation}

Using $\sigma^{\mathrm{t}}=\sigma/\vartheta_{\sigma}$ gives
\begin{equation}
\frac{\sigma_{\pm}(\Lambda)}{\rho_{\pm}(\Lambda)}=\frac{\vartheta_{\sigma,\pm}(\Lambda)}{1+\vartheta_{\sigma,\pm}(\Lambda)}.\label{eq:spin_ratio_universal}
\end{equation}

At the crossing, we match $\rho_{+}=\rho_{-}$ and $\sigma_{+}=\sigma_{-}$ on their common support. Equation \eqref{eq:spin_ratio_universal} then gives $\vartheta_{\sigma,+}=\vartheta_{\sigma,-}$. With the initial spin filling $\vartheta_{\sigma}^{(0)}=1$, this yields $\vartheta_{\sigma}^{(\mathcal{W})}=1$ on every branch retained in the construction.

\textbf{1. Common inner sector, $|k|<B$. } Substituting $\rho^{\mathrm{t}}=\rho/\vartheta_{\rho}$ into the local charge equations gives
\begin{align}
\frac{\rho_{+}(k)}{\vartheta_{\rho,+}(k)} & =\frac{1}{2\pi}+\sigma_{+}(k),\label{eq:YG_alg_rep}\\
\frac{\rho_{-}(k)}{\vartheta_{\rho,-}(k)} & =\frac{1}{2\pi}-\sigma_{-}(k).\label{eq:YG_alg_att}
\end{align}

Dividing by the corresponding particle densities yields
\begin{align}
\frac{1}{\vartheta_{\rho,+}(k)} & =\frac{1}{2\pi\rho_{+}(k)}+\frac{\sigma_{+}(k)}{\rho_{+}(k)},\label{eq:YG_inv_rep}\\
\frac{1}{\vartheta_{\rho,-}(k)} & =\frac{1}{2\pi\rho_{-}(k)}-\frac{\sigma_{-}(k)}{\rho_{-}(k)}.\label{eq:YG_inv_att}
\end{align}

Because the particle densities are continuous, subtraction removes the common charge term:
\begin{equation}
\frac{1}{\vartheta_{\rho,+}(k)}=\frac{1}{\vartheta_{\rho,-}(k)}+\frac{\sigma_{+}(k)}{\rho_{+}(k)}+\frac{\sigma_{-}(k)}{\rho_{-}(k)}.\label{eq:YG_subtraction_mid}
\end{equation}

With Eq. \eqref{eq:spin_ratio_universal}, one crossing from $(\mathcal{W}-1,0^{-})$ to $(\mathcal{W},0^{+})$ obeys
\begin{equation}
\frac{1}{\vartheta_{\rho,+}(k)}=\frac{1}{\vartheta_{\rho,-}(k)}+2\frac{\vartheta_{\sigma}(k)}{1+\vartheta_{\sigma}(k)}.\label{eq:YG_recursion_inner}
\end{equation}

Since $\vartheta_{\sigma}=1$, the inverse filling increases by one at each crossing. Starting from $\vartheta_{\rho,0}=1$ therefore gives
\begin{equation}
\vartheta_{\rho,\mathrm{in}}^{(\mathcal{W})}=\frac{1}{\mathcal{W}+1}.\label{eq:YG_result_inner}
\end{equation}

\textbf{2. Outer sector, $B<|k|<Q$. } No spin roots are supported in this interval, and the delta-function contribution from the spin kernel vanishes. Both one-sided equations reduce to
\begin{equation}
\frac{\rho_{\pm}(k)}{\vartheta_{\rho,\pm}(k)}=\frac{1}{2\pi}.\label{eq:YG_alg_outer}
\end{equation}

Continuity of $\rho$ then implies that the inverse filling has zero increment. Hence
\begin{equation}
\vartheta_{\rho,\mathrm{out}}^{(\mathcal{W})}=1.\label{eq:YG_result_outer}
\end{equation}

\textbf{3. The particle root density. } In the inner sector, rearranging the repulsive-side equation~\eqref{eq:YG_alg_rep} gives
\begin{equation}
\rho(k)\left[\frac{1}{\vartheta_{\rho}}-\frac{\sigma}{\rho}\right]=\frac{1}{2\pi},\qquad\rho(k)=\frac{1}{2\pi(\vartheta_\rho^{-1}-1/2)}.\label{eq:YG_rho_recon_inner}
\end{equation}

Using $\vartheta_{\rho}=1/(\mathcal{W}+1)$ and $\sigma/\rho=1/2$ gives
\begin{equation}
\rho_{\mathcal{W}}^{\mathrm{in}}(0^{+})=\frac{1}{2\pi(\mathcal{W}+1/2)}=\frac{1}{\pi(2\mathcal{W}+1)}.\label{eq:YG_rho_inner}
\end{equation}

In the outer sector, $\sigma=0$ and
\begin{equation}
\rho(k)\frac{1}{\vartheta_{\rho}}=\frac{1}{2\pi},\qquad\rho(k)=\frac{\vartheta_\rho}{2\pi},\qquad\rho_{\mathcal{W}}^{\mathrm{out}}(0^{+})=\frac{1}{2\pi}.\label{eq:YG_rho_recon_outer}
\end{equation}

Thus, for $\mathcal{W}\geq0$ at $c\to0^{+}$,
\begin{equation}
\rho_{\mathcal{W}}(k;0^{+})=\begin{cases}
\dfrac{1}{\pi(2\mathcal{W}+1)}, & |k|<B_{\mathcal{W}}(0^{+}),\\[5pt]
\dfrac{1}{2\pi}, & B_{\mathcal{W}}(0^{+})<|k|<Q_{\mathcal{W}}(0^{+}).
\end{cases}\label{eq:YG_rho_final_continuous}
\end{equation}

\subsection{Two-component Bose filling recursion}

For the two-component $SU(2)$ Bose gas, the charge equation contains direct charge--charge scattering, while the charge--spin term has the opposite sign to that in the Yang--Gaudin Fermi gas. On the repulsive side,
\begin{equation}
\rho_{+}^{\mathrm{t}}(k)=\frac{1}{2\pi}+\int_{-Q}^{Q}\varphi_{2}(k-k')\rho_{+}(k')\,\mathrm{d}k'-\int_{-B}^{B}\varphi_{1}(k-\Lambda)\sigma_{+}(\Lambda)\,\mathrm{d}\Lambda.\label{eq:Bose_TBA_rep}
\end{equation}

On the attractive, unbound branch, the two scattering contributions reverse sign:
\begin{equation}
\rho_{-}^{\mathrm{t}}(k)=\frac{1}{2\pi}-\int_{-Q}^{Q}\varphi_{2}(k-k')\rho_{-}(k')\,\mathrm{d}k'+\int_{-B}^{B}\varphi_{1}(k-\Lambda)\sigma_{-}(\Lambda)\,\mathrm{d}\Lambda.\label{eq:Bose_TBA_att}
\end{equation}

The spin equation has the same structure as Eq. \eqref{eq:TBA_YG_rep_spin} under the sign convention adopted here.

\textbf{1. Common inner sector, $|k|<B$. } In the delta-function limit, the repulsive and attractive equations become
\begin{align}
\frac{\rho_{+}(k)}{\vartheta_{\rho,+}(k)} & =\frac{1}{2\pi}+\rho_{+}(k)-\sigma_{+}(k),\label{eq:Bose_alg_rep_inner}\\
\frac{\rho_{-}(k)}{\vartheta_{\rho,-}(k)} & =\frac{1}{2\pi}-\rho_{-}(k)+\sigma_{-}(k).\label{eq:Bose_alg_att_inner}
\end{align}

The spin equation gives the same density ratio as in Eq. \eqref{eq:spin_ratio_universal}, with $\vartheta_{\sigma}=1$ for the branch considered. Dividing the two equations by the continuous root densities gives
\begin{align}
\frac{1}{\vartheta_{\rho,+}(k)} & =\frac{1}{2\pi\rho_{+}(k)}+1-\frac{\sigma_{+}(k)}{\rho_{+}(k)},\label{eq:Bose_inv_rep}\\
\frac{1}{\vartheta_{\rho,-}(k)} & =\frac{1}{2\pi\rho_{-}(k)}-1+\frac{\sigma_{-}(k)}{\rho_{-}(k)}.\label{eq:Bose_inv_att}
\end{align}

Subtracting the second equation from the first removes the common charge term and yields
\begin{equation}
\frac{1}{\vartheta_{\rho,+}(k)}=\frac{1}{\vartheta_{\rho,-}(k)}+2-2\frac{\vartheta_{\sigma}(k)}{1+\vartheta_{\sigma}(k)}.\label{eq:Bose_recursion_inner}
\end{equation}

For $\vartheta_{\sigma}=1$, the inverse filling again increases by one per crossing. With the initial condition $\vartheta_{\rho,0}=1$,
\begin{equation}
\vartheta_{\rho,\mathrm{in}}^{(\mathcal{W})}=\frac{1}{\mathcal{W}+1}.\label{eq:Bose_result_inner}
\end{equation}

\textbf{2. Outer sector, $B<|k|<Q$. } The spin contribution is absent outside the support of $\sigma$, leaving
\begin{align}
\frac{\rho_{+}(k)}{\vartheta_{\rho,+}(k)} & =\frac{1}{2\pi}+\rho_{+}(k),\label{eq:Bose_alg_rep_outer}\\
\frac{\rho_{-}(k)}{\vartheta_{\rho,-}(k)} & =\frac{1}{2\pi}-\rho_{-}(k).\label{eq:Bose_alg_att_outer}
\end{align}

After division by the corresponding root densities and subtraction,
\begin{equation}
\frac{1}{\vartheta_{\rho,+}(k)}=\frac{1}{\vartheta_{\rho,-}(k)}+2.\label{eq:Bose_recursion_outer}
\end{equation}

The direct bosonic charge scattering is therefore not cancelled by a spin contribution in the outer sector, and the inverse filling increases by two in each cycle. It follows that
\begin{equation}
\vartheta_{\rho,\mathrm{out}}^{(\mathcal{W})}=\frac{1}{2\mathcal{W}+1}.\label{eq:Bose_result_outer}
\end{equation}

\textbf{3. The particle root density. } In the inner sector, the repulsive-side equation~\eqref{eq:Bose_alg_rep_inner} can be rearranged as
\begin{equation}
\rho(k)\left[\frac{1}{\vartheta_{\rho}}-1+\frac{\sigma}{\rho}\right]=\frac{1}{2\pi}.\label{eq:Bose_rho_recon_inner}
\end{equation}

Substitution of $\vartheta_{\rho}=1/(\mathcal{W}+1)$ and $\sigma/\rho=1/2$ gives
\begin{equation}
\rho_{B,\mathcal{W}}^{\mathrm{in}}=\frac{1}{2\pi(\mathcal{W}+1/2)}=\frac{1}{\pi(2\mathcal{W}+1)}.\label{eq:Bose_rho_inner}
\end{equation}

In the outer sector,
\begin{equation}
\rho(k)\left[\frac{1}{\vartheta_{\rho}}-1\right]=\frac{1}{2\pi},\label{eq:Bose_rho_recon_outer}
\end{equation}

and $\vartheta_{\rho}=1/(2\mathcal{W}+1)$ gives
\begin{equation}
\rho_{B,\mathcal{W}}^{\mathrm{out}}=\frac{1}{4\pi\mathcal{W}}.\label{eq:Bose_rho_outer}
\end{equation}

For $\mathcal{W}\geq1$, the two plateaux are therefore
\begin{equation}
\rho_{B,\mathcal{W}}(k)=\begin{cases}
\dfrac{1}{\pi(2\mathcal{W}+1)}, & |k|<B_{\mathcal{W}}(0^{+}),\\[5pt]
\dfrac{1}{4\pi\mathcal{W}}, & B_{\mathcal{W}}(0^{+})<|k|<Q_{\mathcal{W}}(0^{+}).
\end{cases}\label{eq:Bose_rho_final}
\end{equation}

The unpumped repulsive branch $(\mathcal{W}=0)$ requires separate treatment. Its outer width vanishes, $Q_{0}-B_{0}=0$, whereas a polarized gas with $P>0$ still contains $N-2M=NP$ unpaired charge roots. Their weight is concentrated at the two boundaries rather than represented by a finite-height outer plateau:
\begin{equation}
\rho_{B,0}(k)=\frac{1}{\pi}\mathbf{1}_{|k|<B_{0}}+\frac{nP}{2}\delta(k-B_{0})+\frac{nP}{2}\delta(k+B_{0}).\label{eq:Bose_rho_collapse}
\end{equation}

\subsection{Generalized hydrodynamic evolution}\label{sec:sm-ghd-evolution}

Away from the noninteracting point, the slow interaction ramp can be described at the Euler scale by generalized hydrodynamics (GHD)~\cite{Bertini2016,CastroAlvaredo2016,Bastianello2019,Scopa2022}. The central assumption is local quasistationarity: on mesoscopic scales, each fluid cell is represented by a stationary generalized Gibbs ensemble of the homogeneous Hamiltonian at the instantaneous coupling $c(t,x)$. This local state is specified by the root densities $\rho_{a}(t,x,\lambda)$, or equivalently by the filling functions
\begin{equation}
\vartheta_{a}(t,x,\lambda)=\frac{\rho_{a}(t,x,\lambda)}{\rho_{a}^{\mathrm{t}}(t,x,\lambda)}.
\label{eq:sm-ghd-filling}
\end{equation}

The interactions between quasiparticles are incorporated through dressing. For a bare one-particle quantity $h_{a}(\lambda)$,
\begin{equation}
h_{a}^{\mathrm{dr}}(\lambda)=h_{a}(\lambda)+\sum_{b}\int\mathrm{d}\mu\,\mathcal{K}_{ab}(\lambda-\mu;c)\,\vartheta_{b}(\mu)\,h_{b}^{\mathrm{dr}}(\mu).
\label{eq:sm-ghd-dressing}
\end{equation}

With the convention of Eq.~\eqref{eq:appC-TBA_equations},
\begin{equation}
\bigl(p_{a}'\bigr)^{\mathrm{dr}}(\lambda)=2\pi\hbar\,\rho_{a}^{\mathrm{t}}(\lambda),\qquad v_{a}^{\mathrm{eff}}(\lambda)=\frac{\bigl(e_{a}'\bigr)^{\mathrm{dr}}(\lambda)}{\bigl(p_{a}'\bigr)^{\mathrm{dr}}(\lambda)}.
\label{eq:sm-ghd-effective-velocity}
\end{equation}

At the Euler scale, quasiparticles obey the phase-space continuity equation
\begin{equation}
\partial_{t}\rho_{a}+\partial_{x}\!\left(v_{a}^{\mathrm{eff}}\rho_{a}\right)+\partial_{\lambda}\!\left(a_{a}^{\mathrm{eff}}\rho_{a}\right)=0,
\label{eq:sm-ghd-continuity}
\end{equation}
or, equivalently,
\begin{equation}
\partial_{t}\vartheta_{a}+v_{a}^{\mathrm{eff}}\partial_{x}\vartheta_{a}+a_{a}^{\mathrm{eff}}\partial_{\lambda}\vartheta_{a}=0.
\label{eq:sm-ghd-advection}
\end{equation}

Here $v_{a}^{\mathrm{eff}}$ is the effective velocity governing quasiparticle propagation in real space, whereas $a_{a}^{\mathrm{eff}}$ is the effective acceleration in rapidity space generated by the time-dependent interaction.

For the spatially homogeneous state under the uniform ramp $c=c(t)$, the real-space derivative in Eq.~\eqref{eq:sm-ghd-advection} vanishes and the effective acceleration is
\begin{equation}
\begin{aligned}
a_a^{\mathrm{eff}}(\lambda)&=\frac{f_a^{\mathrm{dr}}(\lambda)}{(p_a')^{\mathrm{dr}}(\lambda)},\\
f_a(\lambda)&=\partial_t c\sum_b\int\mathrm d\mu\,\partial_c\Theta_{ab}(\lambda-\mu;c)\rho_b(\mu).
\end{aligned}
\label{eq:sm-ghd-effective-acceleration}
\end{equation}

Here $\Theta_{ab}$ is the scattering phase in the chosen counting convention. In the rapidity convention used here, $p_{a}(\lambda)$ has no explicit dependence on $c$. The effective acceleration therefore originates entirely from the collective contribution associated with the coupling dependence of the scattering phases.

With $s=\operatorname{sgn}(c)$, the phase matrices are
\begin{equation}
\begin{aligned}
\Theta_{\mathrm{YG}}(u;c)&=\begin{pmatrix}0&-\theta_1(u;c)\\-s\theta_1(u;c)&s\theta_2(u;c)\end{pmatrix},\\[4pt]
\Theta_{\mathrm{BG}}(u;c)&=\begin{pmatrix}-\theta_2(u;c)&\theta_1(u;c)\\-s\theta_1(u;c)&s\theta_2(u;c)\end{pmatrix}.
\end{aligned}
\label{eq:sm-scattering-phase-matrices}
\end{equation}

These matrices satisfy $\mathcal K_{ab}=-\partial_u\Theta_{ab}/(2\pi)$ and reproduce Eq.~\eqref{eq:sm-kernel-matrices}.

These equations govern the smooth evolution within a fixed Bethe-ansatz sector. At $c=0$, the repulsive and attractive descriptions must be connected by the matching rules derived in Sec.~\ref{sec:sm-counting} and the filling recursions above.

\subsubsection{Comparison with finite-size Bethe roots}
\label{sec:sm-bae-ghd-comparison}

Figure~\ref{fig:sm-bae-ghd} compares finite-size BA solutions with the thermodynamic GHD evolution in both gases. The continuous surfaces show the charge-root density $\rho(k,\gamma)$, and the markers on the lower planes show the discrete charge rapidities for $N=L=24$, $M=6$, and $P=0.5$. The boundary sheets are constructed from the charge-edge roots defined in Eq.~\eqref{eq:sm-finite-boundary-roots}.

\begin{figure}[htbp]
	\centering
	\includegraphics[width=0.54\textwidth]{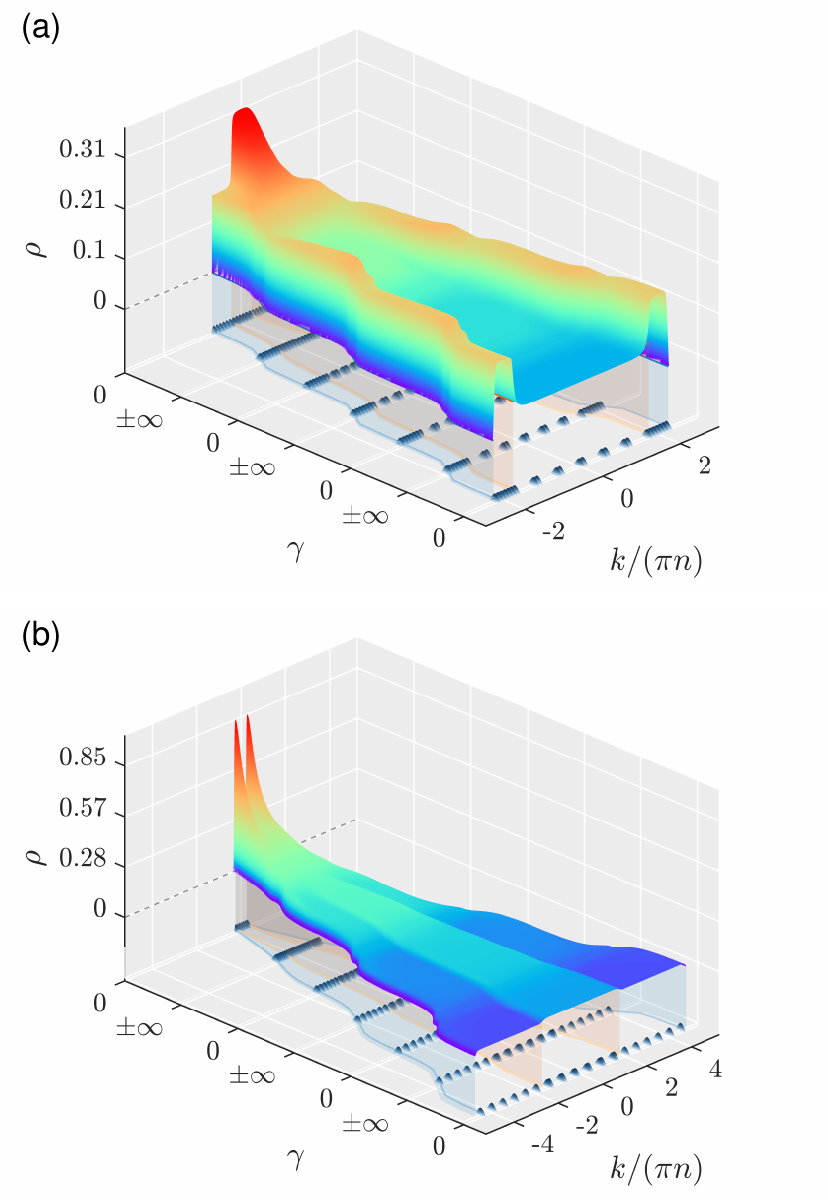}
	\caption{\textbf{Finite-size Bethe roots and thermodynamic GHD evolution.}
		\textbf{(a)} YG gas and \textbf{(b)} two-component Bose gas, both with discrete $N=24$ and $M=6$.
		Both finite-size systems have $L=N$ and $P=0.5$. Coloured surfaces show the continuous GHD charge-root density, and blue markers on the lower planes show the discrete charge rapidities. Orange and blue sheets show the inner and outer boundaries constructed from the finite-size roots. The repeated $0\to\pm\infty\to0$ sequence denotes successive interaction cycles. In (b), the weak-coupling endpoint is evaluated at $c=0.05$; the $\mathcal W=0$ peak therefore remains finite rather than reaching the singular $c\to0^+$ limit.}
	\label{fig:sm-bae-ghd}
\end{figure}

At weak coupling, $B_{\mathcal W}$ separates the central sector containing spin rapidities from the outer sectors, while $Q_{\mathcal W}$ marks the full charge support. The discrete roots follow the evolving support of the GHD distribution and the motion of these boundaries. Their boundary positions retain the finite-size shifts discussed in Sec.~\ref{sec:sm-polarization} and Table~\ref{tab:sm-boundary-shifts}. At intermediate coupling, the boundary roots are obtained from the finite-size BA equations.

At the noninteracting crossings, the continuous rapidities must be connected using the quantum-number relabeling derived in Sec.~\ref{sec:sm-counting} and the filling recursions in this section. The comparison thus connects the finite-size rearrangement with the continuous density evolution. In the BG panel, the weak-coupling endpoint is $c=0.05$, which keeps the initial-branch peak finite. Its singular $c\to0^+$ limit is given separately in Eq.~\eqref{eq:Bose_rho_collapse}.
\FloatBarrier

\section{Haldane--Wu fractional exclusion statistics and composite-particle counting}
\label{sec:sm-fes}

Starting from a zero-temperature state, we follow the gas branch through an adiabatic interaction cycle. As the repulsion increases, the charge rapidities spread apart. At the crossing through $c=0$, the rapidities vary continuously, but their Bethe quantum numbers must be rearranged. Equations~\eqref{eq:YG_IW} and~\eqref{eq:Bose_IW} show how this relabeling leaves holes between occupied charge quantum numbers. These holes are present even for a state prepared at zero temperature and persist as long as the system follows the metastable branch. In the counting below, we treat one charge quasiparticle and its share of the holes produced by the cycle as a composite particle, as illustrated in Fig.~2(d) of the main text.

\subsection{Fractional exclusion statistics}

In Haldane--Wu statistics~\cite{Haldane1991,Wu1994}, the number $D_i$ of available single-particle states in quasimomentum interval $i$ at fixed $\alpha_{ij}$ is given by
\begin{equation}
D_i=G_i^0-\sum_j\alpha_{ij}N_j,
\end{equation}
where $G_i^0$ is the number of bare states in interval $i$, $N_j$ is the particle number in interval $j$, and $\alpha_{ij}$ is the exclusion statistics parameter. Adding $\Delta N_j$ particles of type $j$ changes the number $D_i$ of single-particle states available to a particle of type $i$ according to
\begin{equation}
\Delta D_i=-\sum_j\alpha_{ij}\,\Delta N_j.
\label{eq:fes-haldane}
\end{equation}

Bose and Fermi statistics correspond to $\alpha_{ij}=0$ and $\alpha_{ij}=\delta_{ij}$, respectively. We consider non-mutual exclusion statistics, for which $\alpha_{ij}=\alpha_i\delta_{ij}$. Here $i$ and $j$ label charge quasimomentum intervals. Adding a particle in interval $i$ changes the number of available states only in that interval, and $\alpha_i$ can vary from one interval to another. Bernard and Wu related exclusion statistics to the Bethe particle--hole equations~\cite{BernardWu1994}. Following the local form used by Zhang \textit{et al.}~\cite{Zhang2022} to describe particle--hole asymmetry, we write
\begin{equation}
\rho^{\mathrm h}(k)=\frac{1}{2\pi}-\alpha(k)\rho(k).
\end{equation}

On the repulsive side of the zero-coupling crossing, $c\to0^+$, the filling $\vartheta_{\mathcal W}(k)$ on each occupied plateau is the ratio of the charge root density $\rho(k)$ to the total charge-state density $\rho^{\mathrm t}(k)$.
\begin{equation}
\rho^{\mathrm t}(k)=\rho(k)+\rho^{\mathrm h}(k)
=\frac{\rho(k)}{\vartheta_{\mathcal W}(k)}.
\end{equation}

As shown in Fig.~2(d) of the main text, we group one charge root and its share of the cycle-generated holes into a composite particle. Each composite particle contains one charge root, so the composite-particle density is $\rho(k)$. All holes on the plateau are assigned to the composite particles, leaving zero remaining hole density. Applying the local particle--hole relation to the composite particles gives
\begin{equation}
0=\frac{1}{2\pi}-\alpha_{\mathcal W}(k)\rho(k).
\label{eq:fes-alpha-density}
\end{equation}

\subsection{Yang--Gaudin gas}

As in Sec.~\ref{sec:sm-ghd}, we write $s=\operatorname{sgn}(c)$ and use the positive kernel
\begin{equation}
\varphi_\ell(u;c)=\frac{1}{2\pi}\frac{\ell|c|}{(\ell|c|/2)^2+u^2}.
\label{eq:fes-positive-kernel}
\end{equation}
Let $\sigma(\Lambda)$ denote the spin root density on $[-B,B]$ at finite coupling. Equations~\eqref{eq:appC-TBA_equations} and~\eqref{eq:sm-kernel-matrices} give the charge equation
\begin{equation}
\rho^{\mathrm t}(k)=\frac{\rho(k)}{\vartheta_{\mathcal W}(k)}
=\frac{1}{2\pi}
+s\int_{-B}^{B}\varphi_1(k-\Lambda;c)\sigma(\Lambda)\,\mathrm d\Lambda .
\label{eq:fes-yg-charge}
\end{equation}
Using Eq.~\eqref{eq:fes-alpha-density} and dividing Eq.~\eqref{eq:fes-yg-charge} by $\rho(k)$, we obtain
\begin{equation}
\alpha_{\mathcal W}^{\mathrm{YG}}(k)=\frac{1}{\vartheta_{\mathcal W}(k)}
-\frac{s}{\rho(k)}\int_{-B}^{B}
  \varphi_1(k-\Lambda;c)\sigma(\Lambda)\,\mathrm d\Lambda .
\label{eq:fes-yg-alpha}
\end{equation}

\textbf{Weak-coupling limit.}
At zero-interaction crossing, the spin filling is $\vartheta_\sigma=1$, so $\sigma^{\mathrm t}=\sigma$. Both models have the same spin BA equation,
\begin{equation}
\sigma(\Lambda)=\int_{-Q}^{Q}\varphi_1(\Lambda-k;c)\rho(k)\,\mathrm dk
-\int_{-B}^{B}\varphi_2(\Lambda-\Lambda';c)
  \sigma(\Lambda')\,\mathrm d\Lambda'.
\label{eq:fes-filled-spin}
\end{equation}
As $c\to0^\pm$, the kernel in Eq.~\eqref{eq:fes-positive-kernel} tends to $\delta(u)$ on both sides of the crossing. In the inner sector, $|k|<B$, Eq.~\eqref{eq:fes-filled-spin} then gives $2\sigma(k)=\rho(k)$, in agreement with Eq.~\eqref{eq:spin_ratio_universal}. The spin integral in Eq.~\eqref{eq:fes-yg-alpha} vanishes in the outer sector, $B<|k|<Q$. Using the fillings in Eqs.~\eqref{eq:yg-inner-sector-filling} and~\eqref{eq:yg-outer-sector-filling}, we find
\begin{equation}
\alpha_{\mathcal W}^{\mathrm{YG}}(k)=
\begin{cases}
\mathcal W^\pm +1-s/2, & |k|<B,\\
1, & B<|k|<Q .
\end{cases}
\label{eq:fes-yg-weak}
\end{equation}
Here, ${\mathcal W}^+= {\mathcal W}; \,  {\mathcal W}^-= {\mathcal W}-1$, so that the inner plateau exhibits coprime FES with the statistical parameter  $\alpha_{\mathcal W}^{\mathrm{YG}}(k;0)=\frac{p}{q}=\frac{3}{2}, \frac{5}{2},\cdots$  
The root densities give an independent check on the repulsive side. At $c\to0^+$, Eqs.~\eqref{eq:YG_rho_inner} and~\eqref{eq:YG_rho_recon_outer} give $\rho_{\mathrm{in}}=1/[\pi(2\mathcal W+1)]$ and $\rho_{\mathrm{out}}=1/(2\pi)$. Equation~\eqref{eq:fes-alpha-density} then gives $(2\mathcal W+1)/2$ and $1$ for the inner and outer exclusion parameters, respectively.

\textbf{Strong-coupling limit.}
At fixed particle density, the charge--spin scattering term in Eq.~\eqref{eq:fes-yg-charge} vanishes as $|c|\to\infty$. Thus $\rho^{\mathrm t}=1/(2\pi)$ and $\rho=\vartheta_{\mathcal W}/(2\pi)$. Equation~\eqref{eq:fes-alpha-density} gives
\begin{equation}
\alpha_{\mathcal W}^{\mathrm{YG}}(k;\infty)
=\frac{1}{\vartheta_{\mathcal W}(k)}
=\begin{cases}
\mathcal W+1, & |k|<B,\\
1, & B<|k|<Q .
\end{cases}
\label{eq:fes-yg-strong}
\end{equation}
In this limit, the bare state density equals the total density of charge Bethe states, so the quantum-number count gives the number of bare states per composite particle directly.

\subsection{Two-component Bose gas}

The BG charge equation also contains a direct charge--charge scattering term. Equations~\eqref{eq:appC-TBA_equations} and~\eqref{eq:sm-kernel-matrices} give
\begin{equation}
\begin{aligned}
\rho^{\mathrm t}(k)=\frac{\rho(k)}{\vartheta_{\mathcal W}(k)}
={}&\frac{1}{2\pi}+s\int_{-Q}^{Q}\varphi_2(k-k';c)\rho(k')\,\mathrm dk'\\
&-s\int_{-B}^{B}\varphi_1(k-\Lambda;c)\sigma(\Lambda)\,\mathrm d\Lambda .
\end{aligned}
\label{eq:fes-bg-charge}
\end{equation}
Combining Eqs.~\eqref{eq:fes-alpha-density} and~\eqref{eq:fes-bg-charge} gives
\begin{equation}
\begin{aligned}
\alpha_{\mathcal W}^{\mathrm{BG}}(k)\rho(k)
={}&\frac{\rho(k)}{\vartheta_{\mathcal W}(k)}
-s\int_{-Q}^{Q}\varphi_2(k-k';c)\rho(k')\,\mathrm dk'\\
&+s\int_{-B}^{B}\varphi_1(k-\Lambda;c)\sigma(\Lambda)\,\mathrm d\Lambda .
\end{aligned}
\label{eq:fes-bg-alpha}
\end{equation}

\textbf{Weak-coupling limit.}
As $c\to0^\pm$, the two integrals in Eq.~\eqref{eq:fes-bg-alpha} tend to $\rho(k)$ and $\sigma(k)=\rho(k)/2$ in the inner sector. The resulting parameter is $\vartheta_{\mathcal W}^{-1}-s+s/2=\vartheta_{\mathcal W}^{-1}-s/2$, the same as in the YG gas. In the outer sector, only the charge scattering term survives, giving $\alpha_{\mathcal W,\mathrm{out}}^{\mathrm{BG}}=\vartheta_{\mathcal W,\mathrm{out}}^{-1}-s$. The thermodynamic limits of Eqs.~\eqref{eq:Bose_inner_filling_finite} and~\eqref{eq:Bose_outer_filling_finite} therefore give
\begin{equation}
\alpha_{\mathcal W}^{\mathrm{BG}}(k;0^\pm)=
\begin{cases}
\mathcal W+1-s/2, & |k|<B,\\
2\mathcal W+1-s, & B<|k|<Q .
\end{cases}
\label{eq:fes-bg-weak}
\end{equation}

At $c\to0^+$ and $\mathcal W\geq1$, Eqs.~\eqref{eq:Bose_rho_inner} and~\eqref{eq:Bose_rho_outer} give $\rho_{\mathrm{in}}=1/[\pi(2\mathcal W+1)]$ and $\rho_{\mathrm{out}}=1/(4\pi\mathcal W)$. Substitution into Eq.~\eqref{eq:fes-alpha-density} yields $(2\mathcal W+1)/2$ and $2\mathcal W$ for the inner and outer exclusion parameters. For $\mathcal W=0$ the outer plateau collapses, as shown in Eq.~\eqref{eq:Bose_rho_collapse}.

\textbf{Strong-coupling limit.}
As $|c|\to\infty$, both scattering integrals in Eq.~\eqref{eq:fes-bg-charge} vanish and $\rho=\vartheta_{\mathcal W}/(2\pi)$. As in the YG gas, the effective exclusion parameter equals the inverse filling,
\begin{equation}
\alpha_{\mathcal W}^{\mathrm{BG}}(k;\infty)
=\frac{1}{\vartheta_{\mathcal W}(k)}
=\begin{cases}
\mathcal W+1, & |k|<B,\\
2\mathcal W+1, & B<|k|<Q .
\end{cases}
\label{eq:fes-bg-strong}
\end{equation}

\subsection{Branch matching at zero coupling}

The attractive branch $(\mathcal W-1,0^-)$ and the repulsive branch $(\mathcal W,0^+)$ meet at the same crossing, with $\mathcal W\geq1$. The charge quantum numbers are relabeled there, while the physical root density $\rho(k)$ remains continuous. By Eq.~\eqref{eq:fes-alpha-density}, the composite-particle exclusion parameter is therefore continuous on each occupied plateau. In the inner sector of either model, Eqs.~\eqref{eq:fes-yg-weak} and~\eqref{eq:fes-bg-weak} give
\begin{equation}
\alpha_{\mathcal W-1,\mathrm{in}}(0^-)
=(\mathcal W-1)+1+\tfrac12
=\mathcal W+\tfrac12
=\alpha_{\mathcal W,\mathrm{in}}(0^+).
\label{eq:fes-crossing-match}
\end{equation}
The YG outer sector has $\alpha_{\mathrm{out}}=1$ on both sides. In the BG outer sector, $\alpha_{\mathcal W-1,\mathrm{out}}(0^-)=2(\mathcal W-1)+2=2\mathcal W=\alpha_{\mathcal W,\mathrm{out}}(0^+)$.

\end{widetext}

\bibliography{FES-qh.bib}


\end{document}